\documentclass[3p,11pt,authoryear]{elsarticle}
\usepackage[T1]{fontenc}
\usepackage[utf8]{inputenc}
\usepackage{amsmath,amssymb,booktabs,tabularx,array,graphicx,xcolor}
\usepackage{microtype}
\usepackage[hidelinks]{hyperref}
\journal{Advances in Space Research}
\biboptions{authoryear,round,sort}
\newcommand{\isotope}[2]{\ensuremath{{}^{#1}\mathrm{#2}}}
\begin{document}
\begin{frontmatter}
\title{Prospects for isotope spectroscopy of ultra-heavy cosmic rays with a segmented silicon telescope: the SuperTIGER excess near the second r-process peak}
\author[a]{Andrei Azhakin\corref{cor1}}
\ead{azhakin.am21@physics.msu.ru}
\author[b]{Ilya Kudryashov}
\ead{ilya.kudryashov.85@gmail.com}
\address[a]{Faculty of Physics, M.~V.~Lomonosov Moscow State University, 1 Leninskie Gory, Building 2, Moscow 119991, Russia}
\address[b]{Skobeltsyn Institute of Nuclear Physics, M.~V.~Lomonosov Moscow State University, 1 Leninskie Gory, Building 2, Moscow 119991, Russia}
\cortext[cor1]{Corresponding author.}
\begin{abstract}
We simulate a ten-year search for isotope anomalies near the second r-process peak with a tonne-scale segmented silicon telescope operating at the Sun--Earth L1 point and using the energy-loss method of the Cosmic Ray Isotope Spectrometer (CRIS). The widths of the reconstructed mass peaks depend on fluctuations in the energy deposited along each ion's track, so we model these fluctuations with CCGeant4. This new heavy-ion transport package tracks charge exchange and includes relativistic corrections to the production of $\delta$ electrons. Accounting for both effects is crucial to predicting how well the telescope can resolve neighbouring heavy isotopes.

If r-process ejecta from a young nearby source account for the SuperTIGER excess near the second r-process peak relative to the trend for lighter volatile elements, the isotope ratios of tellurium, iodine and xenon each differ from the Galactic reference by at least $3\sigma$ in every simulated mission.
\end{abstract}
\end{frontmatter}

\section{Introduction and scientific objectives}
\label{sec:introduction}

Through zirconium (atomic number $Z=40$), the cosmic-ray source abundances inferred from SuperTIGER measurements are consistent with preferential injection of refractory elements from interstellar grains \citep{Murphy2016}. The inferred source abundances of the heavier volatile elements In, Sn, Sb, Te, I, Xe, and Cs exceed the trend extrapolated from lighter volatiles. Because these elements lie near the second abundance peak of rapid neutron capture (the r-process), at mass number $A\simeq130$, \citet[Fig.~10 and Sec.~7]{Osborn2026} suggest that freshly synthesized r-process material could account for the excess. Using cosmic-ray tracks accumulated in meteoritic olivine over tens to hundreds of Myr, OLIMPIYA inferred much lower abundances of elements from In to Xe relative to Ba than those measured by SuperTIGER. For example, the SuperTIGER abundances at the top of the atmosphere give about 1.6 xenon nuclei per barium nucleus \citep[Table~1]{Osborn2026}, compared with about 0.3 in the meteorite record \citep[Fig.~26]{Gorbunov2024}. Given this pattern, we ask whether isotope measurements could reveal a recent contribution from a nearby r-process source. For these measurements we propose a segmented silicon telescope similar to CRIS (see Section~\ref{sec:framework} for a detailed description).

The Sn--Te, Cs--Ba and I--Xe decay chains offer complementary isotope tests of this excess, with roughly an order of magnitude separating the successive half-lives of $^{126}$Sn (0.21~Myr), $^{135}$Cs (1.46~Myr) and $^{129}$I (16.1~Myr) \citep{Kondev2026}. An injection efficiency common to isotopes of one element cancels in their ratio at the source. Radioactive decay changes the isotope ratios in fresh ejecta. In the calculation of \citet[Table~26]{Sprouse2022}, for example, nearly all nuclei with mass number 129 are still $^{129}$I ten years after synthesis. Because little of its stable daughter $^{129}$Xe has formed, adding such ejecta to the local flux could raise $^{129}$I/$^{127}$I along with the ratios of $^{134}$Xe and $^{136}$Xe to $^{129}$Xe. The shorter-lived $^{126}$Sn and $^{135}$Cs feed stable Te and Ba.

A reverse shock in ejecta from a neutron star merger or a magnetar giant flare can accelerate the newly synthesized nuclei. In either case the heavy nuclei supplied near the second peak can be almost entirely of r-process origin \citep{Komiya2017,Patel2026}. In the models of \citet[Fig.~5]{Patel2026}, giant flares produce nuclei up to the second peak and, together with supernovae, can account for the time-averaged cosmic-ray enhancement above $Z\simeq40$. Applied to the Local Bubble supernova history \citep{Zucker2022}, the flare rate inferred from \citet{Trigg2026} gives several SGR~1806$-$20-like giant flares in the past 14~Myr, assuming a typical local population.

A neutron star merger can also produce actinides \citep{Eichler2019Actinides} and could dominate the local r-process flux for several Myr if it occurred nearby \citep{Komiya2017}. A recent peak in actinide deposition on Earth would strengthen that interpretation. In a deep-sea crust recording two influxes of interstellar $^{60}$Fe, \citet{Koll2026} found a steadier $^{244}$Pu flux and no detectable $^{247}$Cm. For their adopted production ratios, the curium limit places the synthesis of the sampled plutonium at least 90~Myr ago. This weighs against a recent nearby merger if it also supplied a substantial share of the actinides reaching Earth.

Fragmentation and ionization losses limit how far ultra-heavy nuclei can travel at low energies and how long a burst can contribute to the local flux. The low gas density of the Local Bubble reduces fragmentation near the Sun, particularly for the heaviest primaries \citep{Combet2005}. Two primary isotopes with similar destruction cross sections can retain nearly their source ratio even when both fluxes are strongly attenuated, provided that little of either isotope is produced in transit. For elements with appreciable secondary production, recovering the source ratio requires a fragmentation model. In particular, analyses of neon data from the Cosmic Ray Isotope Spectrometer (CRIS) aboard the Advanced Composition Explorer \citep{Stone1998} inferred source $^{22}$Ne/$^{20}$Ne ratios from 0.32 to 0.47, nearly a factor of 1.5 apart \citep[Appendix~B.2]{FerronatoBueno2024}. We therefore give priority to pairs in which both isotopes are predominantly primary.

The enhanced $^{22}$Ne/$^{20}$Ne ratio measured by CRIS allowed \citet{Binns2005Ne} to estimate the contribution of Wolf--Rayet winds to the cosmic-ray source material. In the CRIS measurements from Cu through Sr, only a few events contributed to the $^{76}$Ge peak, and for Se, Kr and Sr the instrument reported two mass groups per element \citep[Table~1]{Binns2022}. Resolving the individual Ge, Se and Kr isotopes would extend this test to higher masses because adding massive-star ejecta to protosolar material changes the isotope ratios at the source. For example, the yields of \citet{WoosleyHeger2007} give lower $^{82}$Se/$^{80}$Se and $^{82}$Se/$^{76}$Se for the mixture, with the ratio to $^{76}$Se more sensitive to the choice of neutrino-driven wind model.

We define the \emph{fresh fraction} as the share of an element's local interstellar flux supplied by newly synthesized ejecta from a young nearby source. At the second peak we ask how small a fresh fraction of Sn, Sb, Te, I, Xe or Cs a ten-year exposure could detect. We then predict the isotope ratios of these elements for the case in which the nearby source supplies the elemental excess measured by SuperTIGER. With Ge, Se and Kr we ask how precisely the measured isotope ratios could constrain the contribution of massive-star ejecta.

\section{Telescope, exposure and incident spectra}
\label{sec:framework}

\begin{figure}[!htbp]
  \centering
  \input{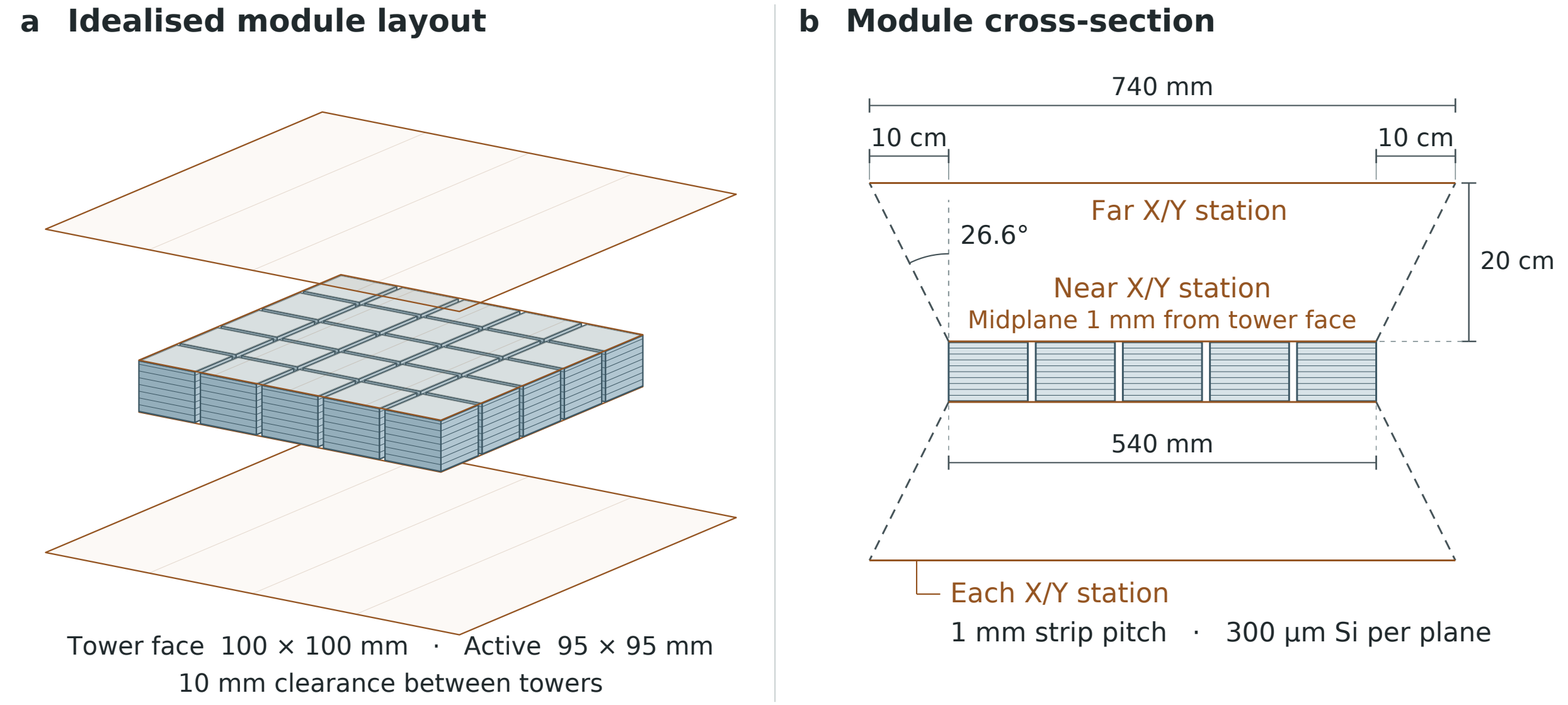}%
  \caption{Idealised layout of the silicon detectors. (a) One of eight modules, with tracking stations shared by its 25 towers. (b) Cross-section through the module. Dashed lines join the edges of the near and far tracking stations.}
  \label{fig:reference_stack}
\end{figure}

The proposed telescope has eight double-ended modules, each with a $5\times5$ array of stopping towers separated by 10~mm (Fig.~\ref{fig:reference_stack}). Each tower contains 50 silicon layers of 1~mm active thickness, with 0.5~mm gaps to preserve acceptance for inclined tracks. Guard rings leave a $95\times95$~mm$^2$ active area on each $100\times100$~mm$^2$ wafer, giving 1.81~m$^2$ per side across the 200 towers. At each end of the module, a thin aluminium entrance window lies in front of the tracking stations. An incoming ion crosses two tracking stations on its entrance face before reaching the tower, where successive layers measure its energy loss down to the stopping point. The near station lies 1~mm from the tower ends and spans the 540~mm array, while the far station extends 100~mm beyond each edge to accept more inclined tracks. The two orthogonal strip planes in each station are separated by 0.5~mm.

Silicon wafers accounted for about 11\% of the 29.2~kg CRIS instrument \citep[Table~1 and Sec.~4.2]{Stone1998}. At the tonne scale, sharing the tracker and support structure among the towers of each module should allow a larger fraction of the instrument mass to go to active silicon. Therefore, we assume about 20\% for the stopping towers.

At the first Sun--Earth Lagrange point (L1), where ACE/CRIS operates, low-energy ions reach the telescope without a geomagnetic cutoff. Between 1997 and 2019, CRIS lost about 4.4\% of its observing time, mainly during periods of intense solar activity \citep[Sec.~2]{Binns2022}. We therefore allow for a 5\% loss over a ten-year mission beginning at solar minimum, leaving 9.5 years of exposure. A compact monitor like RADMON on Aalto-1 could flag such periods from the proton count rate \citep{Gieseler2020RADMON}.

\subsection{Silicon response}
For ACE/CRIS, energy-loss fluctuations and multiple Coulomb scattering dominated the mass resolution, with smaller contributions from uncertainties in the measured energy deposits and trajectories \citep{Stone1998,Yanasak2001}. At higher $Z$, the pulse-height defect reduces the measured signal for a given energy deposit in silicon and could complicate isotope identification. However, beam measurements show narrow pulse-height peaks for heavy fission fragments ($\sigma=0.6$--$1.0$~MeV) \citep{Gomez2025PHD} and for stopped $^{208}$Pb ions at 139~MeV total energy \citep[Fig.~2(a)]{Weijers2002PHD}. We therefore assume that calibration corrects for the mean pulse-height defect and that its residual fluctuations add negligible width.
We omit channeling, assuming that the small angular intervals around crystal axes and planes can be excluded with negligible loss of acceptance.

We assume that the energy calibration and position-dependent maps of each wafer's thickness and dead layers reach a precision comparable to that achieved by CRIS \citep[Sec.~4.2.3]{Stone1998}. With this calibration, we focus on the intrinsic limits to mass resolution set by fluctuations in energy loss and scattering. Electron capture and stripping broaden the loss distribution \citep{Weick2000} and can limit mass resolution, as found in $^{84}$Kr beam tests and simulations of glass track detectors \citep{Weaver2006RIO}. Relativistic corrections to ion--electron energy transfer also affect the width \citep{Scheidenberger1996Straggling}. We therefore simulate energy deposition in individual wafers using CCGeant4 with GLOBAL electron-capture and loss cross sections and elastic scattering between finite-sized nuclei \citep{AzhakinKudryashov2026CCGeant4}. Given the residual discrepancies with beam data, these widths are a physically motivated forecast. A flight instrument would require beam calibration at several angles and stopping depths.

\subsection{Incident elemental spectra}
\label{sec:incident_elemental_spectra}
SuperTIGER measured the energy-integrated abundances of Co through Ba relative to Fe at the top of the atmosphere (TOA) \citep[Sect.~4.2 and Table~1]{Osborn2026}. The local interstellar spectra (LIS) of the individual elements near the second r-process peak have yet to be measured at the lower energies where these nuclei would stop within the telescope's silicon stack. We therefore consider two possibilities for injection. One follows the power law in kinetic energy per nucleon $T$ used by \citet[Eq.~1]{Patel2026}, $\mathrm{d}N/\mathrm{d}T\propto T^{-2.4}$. The other follows the power law in momentum per nucleon $p_n$ used by \citet[Eq.~14]{Komiya2017}, $\mathrm{d}N/\mathrm{d}p_n\propto p_n^{-2.3}$. In each case the Galactic source and the nearby ejecta follow the same law starting at 100~MeV per nucleon. For the same measured elemental abundances, the kinetic-energy law gives more stopping ions and the momentum law gives a more conservative estimate of the telescope's sensitivity.

For the nearby source, we assume that nuclei of all energies fill the same volume. For directly accelerated stable nuclei the resulting local intensity is proportional to $\beta\,\mathrm{d}N/\mathrm{d}T$, where $\beta=v/c$ (\ref{app:lis}). Even in tenuous gas, nuclei of higher rigidity diffuse faster, so they reach the Solar neighbourhood sooner and may already have spread well beyond it when the lower-energy nuclei arrive. Our assumption finds some support in models in which the diffusion coefficient inside the Local Bubble exceeds the Galactic average but is substantially lower in its magnetised wall \citep{Gebauer2015,Korochkin2025}. Under these conditions, nuclei from a local source could spread rapidly throughout the bubble while escaping only slowly through its wall, particularly at low energies \citep{Vieu2022}.

For the TOA integral we adopt the approximate SuperTIGER threshold of 0.8~GeV per nucleon \citep{Hams2015SuperTIGER} and an upper limit of 100~GeV per nucleon. To correct a measured element-to-Fe ratio for solar modulation, we start with identical interstellar spectra for the element and Fe, both given by the iron spectrum of \citet[Table~5]{Boschini2021}. We modulate each with its own effective $Z/A$ at the flight-average force-field potential of 543~MV and integrate over the TOA band. Since the starting ratio was unity, the ratio of the two modulated integrals gives the change due to modulation alone. Dividing the measured ratio by this factor gives the interstellar abundance ratio $R_Z^{\rm LIS}$. For example, the measured 6.10 Te nuclei per $10^6$ Fe correspond to 5.83 in interstellar space.

At this potential, a nucleus arriving with 0.8~GeV per nucleon had an interstellar kinetic energy per nucleon of $0.8+0.543\,Z/A$~GeV. The lower edge thus lies close to 1~GeV per nucleon throughout the trans-iron region, although it varies slightly with $Z/A$ and is broadened by the instrument response and the spread in heliospheric energy losses. We therefore use a common interstellar band $B$ from 1 to 100~GeV per nucleon for the abundance ratios inferred from SuperTIGER. At the adopted TOA threshold the rigidities exceed 3~GV, well above the vertical cutoffs during the Antarctic flight, so we neglect geomagnetic screening \citep{Labrador2025Geomagnetic,SmartShea2020Cutoffs}. Above Ba we adopt the element-to-Fe normalizations from \hyperlink{cite.ISO15390}{ISO~15390:2004}.

The integral of the Boschini Fe spectrum over $B$ sets the absolute intensity scale. For an element with corrected abundance $R_Z^{\rm LIS}$, the target intensity is
\begin{equation}
 F_Z=R_Z^{\rm LIS}\int_B J_{\rm Fe}^{\rm Boschini}(T)\,\mathrm dT .
 \label{eq:lis}
\end{equation}
We fit the source strengths to these integrals after Galactic propagation and the decay of any nearby ejecta. In a single-element scan we specify the fraction of $F_Z$ supplied by fresh material and refit the Galactic sources. In the joint SuperTIGER fit the fresh contributions of In through Cs are determined together. In both cases COSMICA takes the resulting spectrum of each isotope at the heliopause and gives its fluence at the telescope. Unless otherwise specified, the quoted counts and thresholds are for the kinetic-energy law.

\subsection{Isotope composition and enrichment scenarios}
\label{sec:secondary_selection}
\label{sec:source_to_instrument}
Our reference source contains 80\% material of protosolar composition \citep{Lodders2025} and 20\% massive-star ejecta by mass, consistent with the $19^{+11}_{-6}$\% inferred from the elemental source abundances by \citet{Murphy2016}. We average the pre-supernova wind and explosion yields of \citet{WoosleyHeger2007} over initial stellar masses of 12--120~$M_\odot$ with $\mathrm{d}N/\mathrm{d}M\propto M^{-2.35}$ and allow 1~Myr between ejection and acceleration. We vary the ejecta mass fraction at the source, $x_\star$, from 0 to 50\% in steps of five percentage points before propagation, refitting the elemental source abundances to the same LIS constraints at each step.

These yields omit the neutrino-driven wind from the proto-neutron star \citep[Fig.~8]{WoosleyHeger2007}. We test its effect on the 80:20 mixture at injection, before Galactic propagation, using the outflow yields of \citet{Farouqi2009}. A separate comparison uses the hot ejecta of \citet{WangBurrows2024Yields}, which include shock-heated matter as well as the wind. The predicted yields vary strongly among wind models, so we describe their effect on the isotope ratios qualitatively and do not assign a separate detection threshold to the wind contribution.

We calculate the interstellar spectrum of each isotope in the leaky-box model, accounting for escape, ionization losses, fragmentation and radioactive decay (\ref{app:lis}). For the escape grammage we adopt the CRIS parametrization \citep{Yanasak2001}, and for each incident isotope we calculate the Glauber--Gribov inelastic cross sections on H and He separately \citep{Grichine2009}. For both targets we take the yield of each fragment per inelastic collision from the HEIR-0.1 hydrogen data \citep{Fleming2018}. This approximation draws some support from beam measurements with projectiles from $^{12}$C to $^{16}$O. Changing the target from H to He changed the yield for a given charge loss $\Delta Z$ but had little effect on the isotope proportions within that group \citep{Webber1990Charge,Webber1990Isotope}. This agreement is particularly relevant when identifying isotopes rarely produced by fragmentation. We assume that the relative yields of different charge losses also carry over to helium and that the prescription extends to projectiles heavier than Ni.

For each isotope, the secondary fraction is the share of its flux supplied by fragmentation or radioactive decay during Galactic propagation. We evaluate this fraction in the reference LIS at 750~MeV per nucleon. Whether a pair is predominantly primary depends on the fragment yields feeding both isotopes. Measurements of fragment yields from trans-iron projectiles on hydrogen, analogous to the experiment with $^{52}$Cr on liquid hydrogen described for TIGERISS by \citet{Ghosh2025Fragmentation}, would constrain these estimates.

For individual elements around and beyond the second peak, we keep the 80:20 isotope composition of the Galactic source and add fresh r-process nuclei from a nearby source. Fragmentation and ionization losses attenuate low-energy heavy nuclei from distant sources, making a nearby event a more likely origin for a large excess in the present flux. We therefore assume that its ejecta travel mainly through the tenuous interior of the Local Bubble, where the accumulated grammage is small enough to neglect fragmentation and energy loss. For one element at a time we assign a fraction $\eta_Z$ of its target interstellar intensity to the fresh component. If $F_Z$ is the elemental intensity integrated over 1--100~GeV per nucleon and $B$ denotes this band, the source fit must give
\begin{equation}
 \int_B J_Z^r(T)\,\mathrm{d}T=\eta_Z F_Z,\qquad
 \int_B J_Z^{\rm bg}(T)\,\mathrm{d}T=(1-\eta_Z)F_Z .
 \label{eq:isotope_lis}
\end{equation}
At each step we refit the Galactic injections to account for the smaller ordinary contribution and the resulting change in the production of lighter fragments. The scan in $x_\star$ varies the isotopic composition of the ordinary source alone.

For the fresh component we adopt the isotope abundances ten years after synthesis from \citet[Table~26]{Sprouse2022}. These yields were constructed to reproduce, after decay, the solar abundances remaining after subtraction of the s-process contribution \citep[$69\leq A\leq204$, Table~1]{Arnould2007}. Applying this pattern to a single source is an important assumption. If several classes of events produce second-peak nuclei in different proportions, an individual source may differ substantially from the solar r-process pattern. We follow parents and daughters to the heliopause through acceleration at $t_{\rm acc}=10$~yr (prompt acceleration) or 1~Myr (delayed acceleration) after synthesis and a subsequent flight of $t_{\rm flight}=0.15$~Myr. For the three fresh radioactive parents studied here, nuclei that stop intact in the telescope have median interstellar energies near 0.5~GeV per nucleon. If the Galactic diffusion coefficient at these energies, $D\simeq3\times10^{28}$~cm$^2$~s$^{-1}$ \citep[Table~1 and Sect.~3.2]{Boschini2020LIS}, applies locally, the rms displacement $\sqrt{6Dt_{\rm flight}}\simeq300$~pc is comparable to the size of the Local Bubble \citep{Zucker2022}.

We calculate the spectrum of each isotope at 1~au with COSMICA \citep{Bacciu2026COSMICA}, using its own mass-to-charge ratio $A/Z$. The model includes diffusion, drifts, convection and adiabatic energy losses. We average the fluences for three ten-year intervals starting at solar minimum in 1986, 1996 and 2008, using the historical heliospheric parameters for each interval \citep{COSMICAParameters2025} (\ref{app:modulation}).

To check the predicted isotope abundances, we compare the modulated reference mixture at 450~MeV per nucleon with the CRIS measurements, combining the published mass groups and normalizing to each elemental total \citep[Table~1]{Binns2022}. From Cu to Sr the populations agree within two quoted errors except for Zn, where the predicted $^{68}$Zn/$^{64}$Zn ratio is 1.08 and CRIS measured 0.337. The stellar yields omit a possible source of $^{64}$Zn in neutrino-driven winds \citep{Hoffman1996Wind}. For Zn alone we therefore distribute the elemental fluence at the telescope among its five measured isotopes in the CRIS proportions at every energy and in every scenario.

\section{Mass reconstruction and detector performance}
\label{sec:reconstruction}

We compared two mass estimates for each stopping ion. In the CRIS $\Delta E$--$E'$ method \citep{Stone1998,Yanasak2001}, each fully traversed layer gives a mass estimate from its energy deposit, the path length inferred from the track and the residual energy deposited downstream. We combine the layer estimates with weights set by their mass resolutions. The second method fits the full profile with a joint likelihood. Successive deposits are correlated because charge states can persist across layer boundaries and delta electrons can reach neighbouring layers.

At matched energies and incidence angles, the two methods gave similar mass widths for wafers much wider than the gaps and thicker than the charge-equilibration length in silicon. We therefore use the weighted $\Delta E$--$E'$ estimate. We exclude tracks that cross from one tower into another because the ion can lose energy, scatter or undergo a nuclear reaction in the intervening material.

\subsection{Mass resolution versus energy, angle and segmentation}
\label{sec:mass_width}

Here we consider ions that stop in silicon through electromagnetic interactions alone. We define $\sigma_A$ as the standard deviation of the reconstructed mass of a single isotope, in atomic mass units (u). Incident energies in this section refer to the entrance to the stopping stack.

\paragraph{Compact and widely spaced layers}
Because energetic delta electrons can escape a thin wafer and suppress the high-energy tail of its signal, the distribution of deposited energies can be appreciably narrower than that of primary-ion energy losses \citep{Codino2003Silicon,Magrin2022Delta}. Nearby wafers can collect escaping electrons. Increasing the gap reduces this contribution as the next wafer subtends a smaller solid angle, but the ion retains its charge state across the vacuum gap. For paths shorter than the charge-equilibration length, energy-loss fluctuations retain a dependence on the entrance charge state \citep{Sigmund1992Charge}.

\begin{figure}[!htbp]
  \centering
  \includegraphics[width=0.485\linewidth]{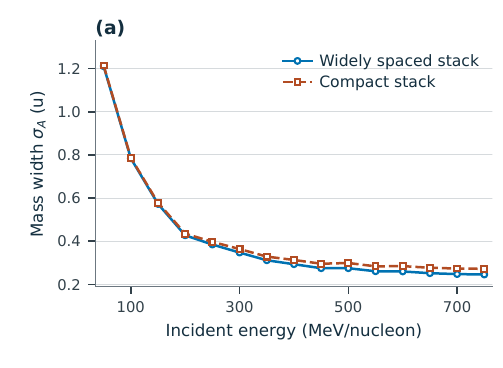}\hfill
  \includegraphics[width=0.485\linewidth]{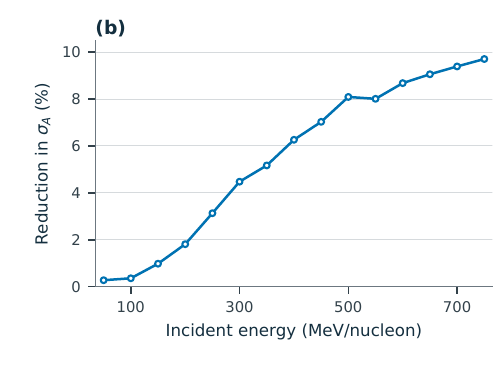}
  \caption{Normally incident $^{138}$Ba in compact and widely spaced stacks of 0.5~mm silicon wafers. (a) Reconstructed mass width $\sigma_A$. (b) Percentage reduction in mass width with wider spacing, $100\,(\sigma_{A,\mathrm{compact}}-\sigma_{A,\mathrm{spaced}})/\sigma_{A,\mathrm{compact}}$.}
  \label{fig:ba_spacing}
\end{figure}

In the CCGeant4 calculation for $^{138}$Ba at normal incidence, wider spacing reduces $\sigma_A$ from 0.364 to 0.348~u at 300~MeV per nucleon (4.5\%) and by 9.7\% at 750~MeV per nucleon (Fig.~\ref{fig:ba_spacing}). The gain is modest because the layers near the end of the track carry most of the mass information. There the slowing ion produces few delta electrons energetic enough to escape the silicon, while charge exchange still contributes to energy-loss fluctuations in both stacks.

At oblique incidence, multiple scattering introduces correlated path-length errors in successive layers. Before combining the layer measurements, we subtract from each energy-loss residual the part predicted by the residuals in the preceding layers. The early layers can then contribute more to isotope separation, so electron escape matters more. However, wide gaps reduce acceptance most strongly at oblique incidence, and therefore we retain a compact stack.

\begin{figure}[!htbp]
  \centering
  \includegraphics[width=\linewidth]{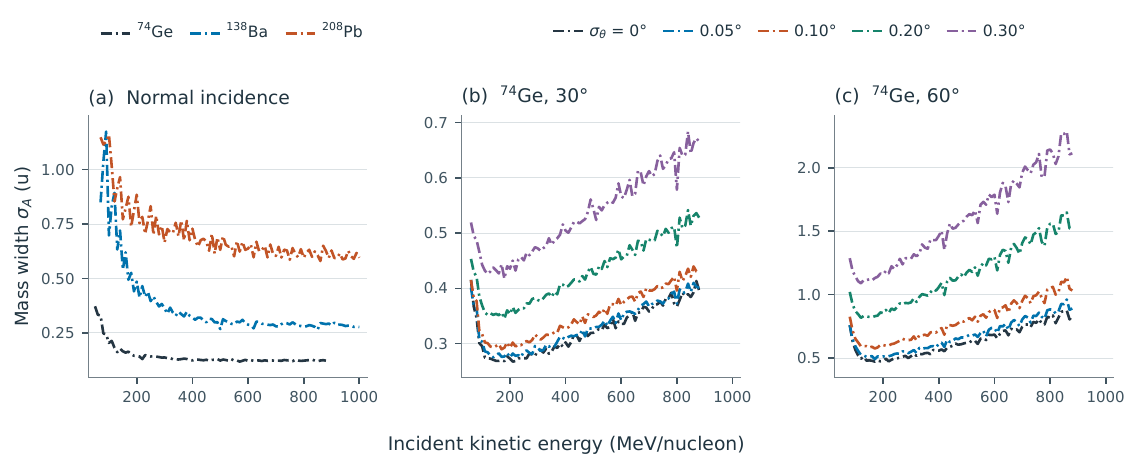}
  \caption{Mass width $\sigma_A$ for 1~mm silicon layers. (a) $^{74}$Ge, $^{138}$Ba and $^{208}$Pb at normal incidence with a known entrance direction. (b,c) $^{74}$Ge at $30^\circ$ and $60^\circ$. The true angle has a Gaussian spread $\sigma_\theta$ in the plane of incidence about the angle used in reconstruction. The Ge scan ends at 880~MeV per nucleon, where the mean path to stopping reaches 100~mm.}
  \label{fig:resolution_angle}
\end{figure}

\paragraph{Energy and incidence angle}
We calculate the mass-width grid with CCGeant4 for a stack of silicon layers, each 1~mm thick. We cross-check the grid with MOCADI~4.2g \citep{Iwasa1997MOCADI} using the charge-exchange cross sections, stopping powers, energy-loss fluctuations and angular-scattering distributions from CCGeant4. At normal incidence and 300~MeV per nucleon, $\sigma_A$ is 0.14~u for Ge, 0.36~u for Ba and 0.67~u for Pb with 1~mm layers (Fig.~\ref{fig:resolution_angle}).

Because the inferred path length scales as $1/\cos\theta$, its fractional uncertainty is approximately $\tan\theta\,\sigma_\theta$. Even when the entrance angle is exactly known, scattering inside the stack broadens the mass peak at oblique incidence \citep{Stone1998}. For Ge at $60^\circ$ and 300~MeV per nucleon, the width rises from 0.51~u for a known angle to 0.55, 0.64 and 0.94~u for angular uncertainties of $0.05^\circ$, $0.10^\circ$ and $0.20^\circ$. This dependence motivates a tracker design target of $\sigma_\theta<0.1^\circ$ for inclined tracks (Section~\ref{sec:tracker}).

\begin{figure}[!htbp]
  \centering
  \includegraphics[width=\linewidth]{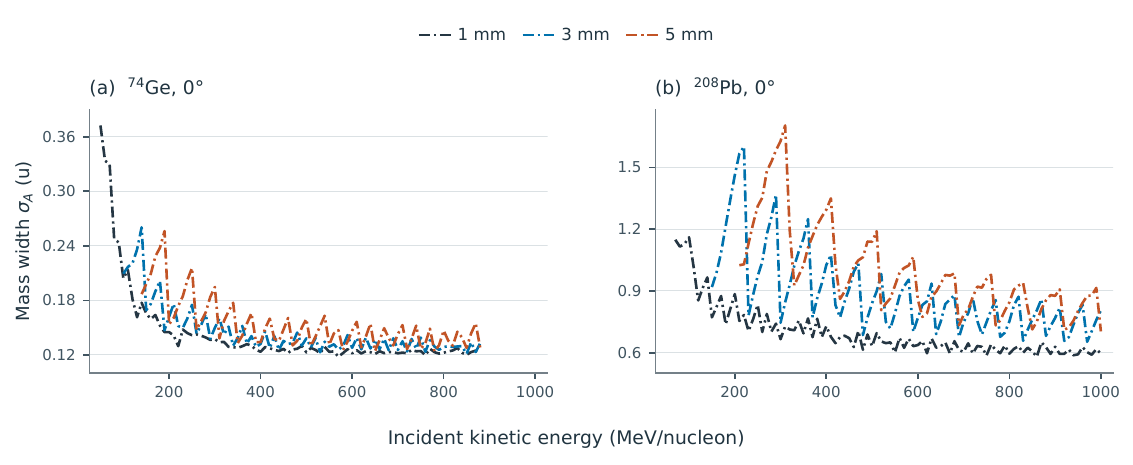}
  \caption{Effect of longitudinal segmentation on the mass widths of $^{74}$Ge and $^{208}$Pb at normal incidence with known entrance direction. The vertical scales differ between panels.}
  \label{fig:resolution_segmentation}
\end{figure}

\paragraph{Layer thickness}
Mass resolution improves when the layers resolve the shape of the $\Delta E$--$E'$ profile near the end of the track. Each layer integrates the deposited energy, so it should be thin on the scale over which the stopping power changes appreciably. At the same energy per nucleon Pb slows over a shorter distance than Ge, so increasing the layer thickness degrades the mass resolution more severely for Pb (Fig.~\ref{fig:resolution_segmentation}). We adopt 1~mm layers.

The mass width also has a sawtooth dependence on incident energy, most clearly visible for 5~mm layers. As the stopping point moves across a layer boundary, the ion fully traverses one more layer, giving an additional $\Delta E$ measurement near the end of the track. The mass peak can then narrow sharply over a small energy interval.

\subsection{Nuclear reactions in the telescope and entrance window}
\label{sec:nuclear_rejection}

The CRIS abundance analysis assumed complete rejection of charge-changing reactions in the instrument \citep[Appendix~A.2]{Binns2022}. At fixed speed the stopping power of a nearly stripped ion scales approximately as $Z^2$. A one-unit loss of charge therefore gives a smaller fractional change in $\mathrm{d}E/\mathrm{d}x$ for heavier nuclei, which prompted us to test the CRIS assumption in our charge range. We estimated the rejection fraction in the entrance tracker and a single stopping tower using the Geant4 FTFP\_BERT physics list for nuclear reactions \citep{Allison2016}, supplemented by CCGeant4 for electromagnetic interactions.

At the measured angle and total deposited energy, we compare the signals layer by layer with the $\Delta E$--$E'$ profiles of intact ions of different $Z$ and $A$. A reaction escapes this test if any one isotope accounts for both the tracker signals and the energy deposits in the stopping tower, even when that isotope differs from the incident ion.

\begin{figure}[!htbp]
  \centering
  \includegraphics[width=\linewidth]{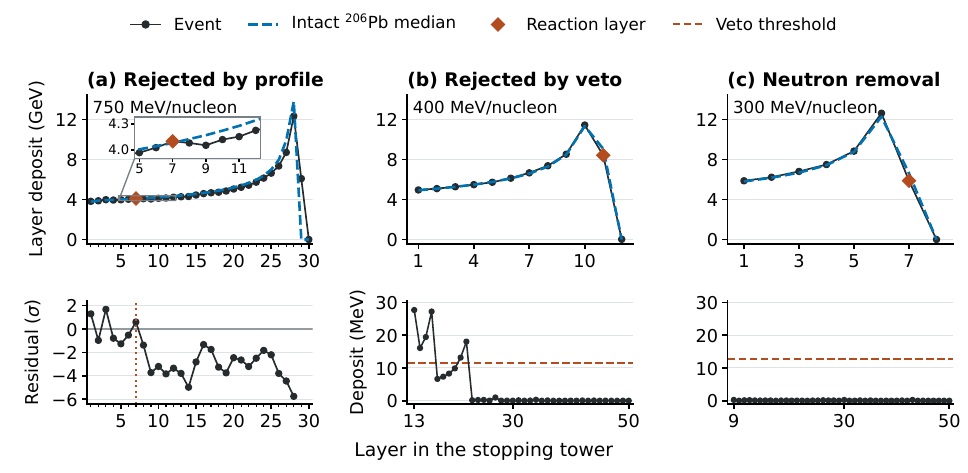}
  \caption{Stopping profiles of three $^{206}$Pb ions at $30^\circ$. (a) The inset shows layers 5--12. After $^{206}$Tl forms in layer 7, the deposits fall below the intact-Pb median. The lower panel gives the deviations at the measured $E'$ in units of the electromagnetic width. (b) A late fission passes the profile test but triggers the veto. (c) The ion loses one neutron in its stopping layer and passes both tests with a profile consistent with $^{206}$Pb. The lower panels in (b) and (c) show downstream deposits against the veto threshold.}
  \label{fig:reaction_profiles}
\end{figure}

CRIS used its rear detector and side guard rings to veto particles leaving the stack \citep[Sec.~4.2]{Stone1998}. In our tower, a signal beyond the apparent stopping point can reveal a reaction product that continued through the silicon. We identify the stopping layer as the last one with a deposit above 1\% of the largest layer signal. We skip the next layer because a delta electron can reach it, then reject the event if a deposit in any deeper layer exceeds both 1~MeV and 0.1\% of the largest signal (Fig.~\ref{fig:reaction_profiles}). The relative threshold allows for electronic pickup from a large stopping pulse.

Across the test sample, the profile alone rejected more than 95\% of charge-changing reactions in silicon with a usable track, rising to about 99\% with the downstream veto. Together the two cuts retained more than 95\% of the usable intact-ion controls, an efficiency we approximate as unity in the count forecast. Most surviving reactions occurred in the tracker or the last two signal layers. About seven in ten were assigned the incident $Z$, some also the incident mass. We therefore follow the CRIS approximation and neglect these events for the peaks accessible at our exposure.

A fragment formed in the aluminium entrance window reaches the tracker with its new charge and can pass as an incident nucleus. We therefore propagate the incident flux through a window of 69~mg\,cm$^{-2}$ of Al at normal incidence, modelled on CRIS \citep[Table~4]{Stone1998}.

When an ion loses only neutrons, its charge stays the same and recoil usually changes its direction only slightly. Subsequent $\Delta E$--$E'$ measurements therefore follow the stopping curve of the daughter isotope. An emitted neutron can escape detection because its mean free path in silicon at a few hundred MeV is tens of centimetres \citep{Finlay1993}. A loss in the stopping layer can even leave a profile consistent with the parent, as in Fig.~\ref{fig:reaction_profiles}c.

For the isotope forecast we combine branching fractions from the Geant4 Binary Light Ion Cascade with Glauber--Gribov total inelastic cross sections in silicon. They give the probability that the first reaction along the stopping path leaves a residue of the same $Z$ with mass number $A-n$. We conservatively assign each such event with $1\le n\le10$ to the daughter peak and treat larger neutron losses as rejected (Section~\ref{sec:abundances}).

\subsection{Entrance direction from the strip tracker}
\label{sec:tracker}

Two X/Y stations separated by $L=200$~mm measure the entrance direction. Each plane contains 300~$\mu$m of silicon with a strip pitch $p=1$~mm. We group adjacent strips whose signals exceed 10\% of the largest signal in that plane and use the signal-weighted centroid of the group with the largest deposit as the hit coordinate. The displacements between stations give the two track slopes.

\begin{figure}[!htbp]
  \centering
  \includegraphics[width=\linewidth]{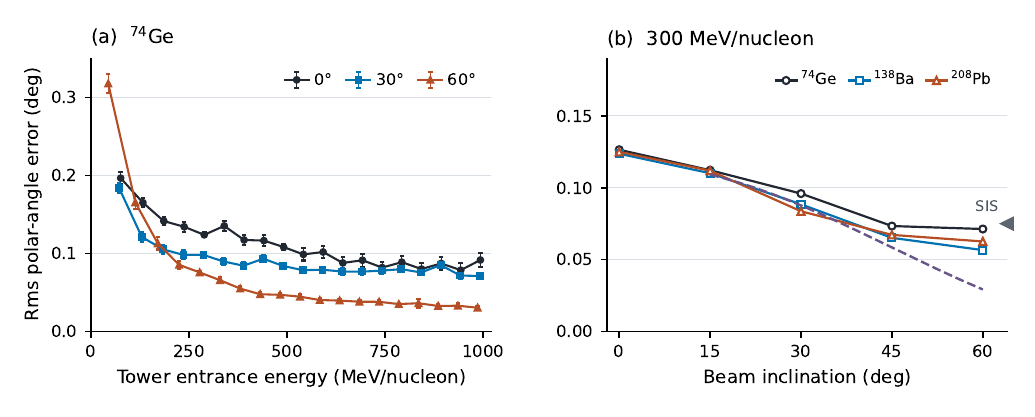}
  \caption{Rms error in the reconstructed polar angle at the tower entrance. (a) $^{74}$Ge at three beam inclinations. Points give the kinetic energy at the tower face and bars show one Monte Carlo standard error on the rms. (b) Angular dependence for three ions at 300~MeV per nucleon at the tower entrance. The dashed curve shows a purely geometric estimate for inclined tracks. The arrow on the right marks the angle-averaged SIS value scaled to our baseline.}
  \label{fig:tracker_polar}
\end{figure}

We simulated ions at five inclinations with uniformly distributed azimuths, including scattering and secondary electrons in the tracker. For tracks recorded in all four planes that reach an active tower face, we compare the reconstructed polar angle with the true angle at that face. Figure~\ref{fig:tracker_polar} shows the rms of this difference. At $60^\circ$ the rms for Ge, Ba and Pb is about $0.06$--$0.07^\circ$ at 300~MeV per nucleon and exceeds $0.1^\circ$ at 100~MeV per nucleon.

For a geometric estimate, let us suppose that a hit is equally likely to fall anywhere within a strip. Assigning it to the strip centre gives an rms position error of $p/\sqrt{12}$. With independent errors at the two stations, the rms error in their coordinate difference is $p/\sqrt{6}$. Dividing by $L$ gives the slope error in either projection. For an inclined track the transverse displacement between hits is $L\tan\theta$, so the polar-angle error is approximately $[p/(\sqrt{6}\,L)]\cos^2\theta$ (dashed curve).

The Solar Isotope Spectrometer (SIS) on ACE had the same pitch, a 60~mm baseline and a reported angular rms of about $0.25^\circ$ averaged over incidence angles \citep[Sec.~3.4]{Stone1998SIS}. The position contribution scales inversely with baseline. Applying that scaling to the quoted SIS value gives $0.075^\circ$ as a geometric reference.

\subsection{Stopping depth and energy coverage}
\label{sec:segmentation}

\begin{figure}[!htbp]
  \centering
  \includegraphics[width=0.96\linewidth]{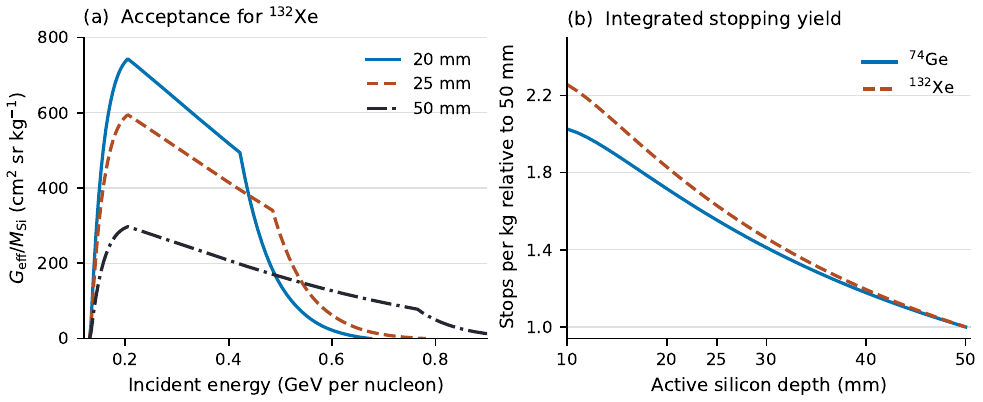}
  \caption{(a) Effective geometric factor per kilogram of active tower silicon for $^{132}$Xe at the incident energy before the entrance window. A track entering either face within $60^\circ$ of the normal must deposit energy in at least three active layers and stop in the same tower. Each accepted path is weighted by the probability of surviving inelastic reactions in Al and Si. (b) Intact stops per kilogram as a function of active depth, integrated over the full energy response. Each curve is normalized to its value at 50~mm.}
  \label{fig:depth}
\end{figure}

The 25~mm tower uses half as much active silicon as the 50~mm tower of the same face area, and therefore its acceptance per kilogram is higher at energies where both depths contain the same tracks. As the incident energy rises, more ions pass through the shallower tower (Fig.~\ref{fig:depth}a). For the depth comparison in Fig.~\ref{fig:depth}b, we weight the detector response by ten-year elemental fluences from ISO spectra \citep{ISO15390}, using the modulation model of \citet{Matthia2013DLR} for a representative solar cycle starting at minimum. The gain in intact stops per kilogram at 25~mm relative to 50~mm is 55\% for Ge and 63\% for Xe.

However, the deeper tower retains longer tracks for which more layers sample the energy-loss profile and improve isotope separation, so the gain in counts at 25~mm overstates the gain in isotope precision.

The choice of depth also depends on the unknown low-energy spectra of trans-iron nuclei. A nearby source could supply a softer component, as proposed for Fe \citep{Boschini2021}, and reduced fragmentation inside the Local Bubble can enhance the low-energy flux of the heaviest primaries more than that of Fe \citep[Table~3]{Combet2005}. The heaviest primaries could thus have softer low-energy spectra than Fe, but where nuclei traverse more gas, fragmentation can preferentially deplete low-energy heavy nuclei and harden their spectra \citep[Fig.~12]{Boschini2020LIS}. Therefore, we adopt a 50~mm depth for its wider energy coverage. For inclined tracks contained in the array, the ranges in silicon give upper stopping energies at the tracker entrance of about 0.8~GeV per nucleon for $^{56}$Fe and 1.3~GeV per nucleon for $^{132}$Xe.

\section{Reconstruction of isotope fractions}
\label{sec:abundances}

\subsection{Simulated missions and isotope fits}

\begin{figure}[!htbp]
\centering
\includegraphics[width=.93\linewidth]{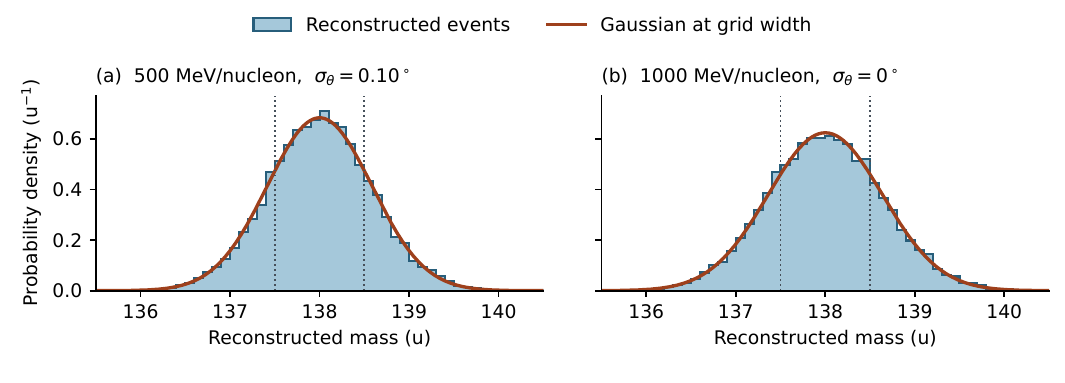}
\caption{Reconstructed masses of simulated intact $^{138}$Ba ions at $30^\circ$ with 1~mm readout layers. The curves are Gaussians centred on 138~u with the tabulated widths of (a) 0.584~u and (b) 0.640~u, derived from the same calibration samples. Dotted lines mark the midpoints to the neighbouring masses. In (a), 16\,000 tracks have an angular uncertainty of $0.10^\circ$ and stop at a mean depth of 23.4~mm. In (b), 10\,000 tracks with an exactly known entrance angle stop at 62.7~mm in the calibration stack, beyond the 50~mm flight depth.}
\label{fig:ba_mass_response}
\end{figure}

We simulate 10\,000 ten-year missions for each composition. First, we calculate which isotopes emerge from the aluminium window and then use the area and angular acceptance of all eight modules to find the expected number of stops for each isotope. A track within $60^\circ$ of the normal must deposit energy in at least three active layers of the same tower, including the layer in which it stops. Poisson fluctuations in the resulting counts give both the counting statistics and the random number of reactions in each mission.

For an ion that stops without a nuclear reaction, we take its nuclear charge $Z$ as known, consistent with the results of Section~\ref{sec:nuclear_rejection}. We model its reconstructed mass with a Gaussian centred on the incident mass number $A$, using the calibrated width for the ion's energy per nucleon and incidence angle at the tower entrance. Figure~\ref{fig:ba_mass_response} compares this shape with masses reconstructed from individual $^{138}$Ba energy-loss profiles. Across the energies tested, the half-width of the central 68\% mass interval generally remains close to the rms width used in the Gaussian model. At low energies the peak can become asymmetric in very narrow energy bands where ions of the same energy stop in either of two adjacent layers. However, this effect diminishes as more fully traversed layers contribute to the mass estimate.

For each track, we interpolate the rms polar-angle uncertainty at the ion's charge, energy per nucleon and inclination at the tower entrance (Section~\ref{sec:tracker}) and use it to obtain the mass width from the grid in Section~\ref{sec:mass_width}. If an ion loses $n$ neutrons in silicon, we conservatively centre its mass response on $A-n$ and retain the same width, so an undetected loss can make the event contribute to a lighter isotope peak and inflate its fitted fraction.

The fit covers all 317 isotopes from Zn through Pb with nonzero reference fluence, including electron-capture isotopes that survive in flight despite their short neutral-atom half-lives. For each track we draw a measured mass $m_i$ from a Gaussian centred on the mass number of the intact nucleus or reaction product, with the calibrated width $\sigma_i$ of that track. We determine the isotope fractions of each element by maximum likelihood, retaining tracks whose measured mass lies within $3\sigma_i$ of an allowed isotope mass. In the likelihood, each track contributes a Gaussian of width $\sigma_i$. For example, a reconstructed Ge mass near 76~u strongly favours $^{76}$Ge when the uncertainty is small, whereas the same measured mass is also consistent with lighter Ge isotopes when the uncertainty is larger. We correct the fitted peak counts for differences in stopping range between isotopes at the same energy per nucleon (\ref{app:reconstruction}).

For comparison, we form a histogram of the same measured masses for each element, including tracks excluded by the individual mass cut. We fit the full histogram by least squares with Gaussian peaks centred on the isotope mass numbers. As in the CRIS analysis of Cu--Ge \citep{Binns2022}, all isotope peaks of an element share one width $\sigma_Z$, which we fit together with the isotope fractions in each simulated mission. After this first fit we discard tracks farther than three fitted widths from every allowed peak and refit until the selection stabilizes. For each ratio, we estimate the detection threshold by interpolating between simulated compositions to find the admixture at which half the missions pass the one-sided $3\sigma$ test against the reference composition. \ref{app:reconstruction} describes both fits and the detection criterion.

\begin{figure}[!tbp]
\centering
\includegraphics[width=.94\linewidth]{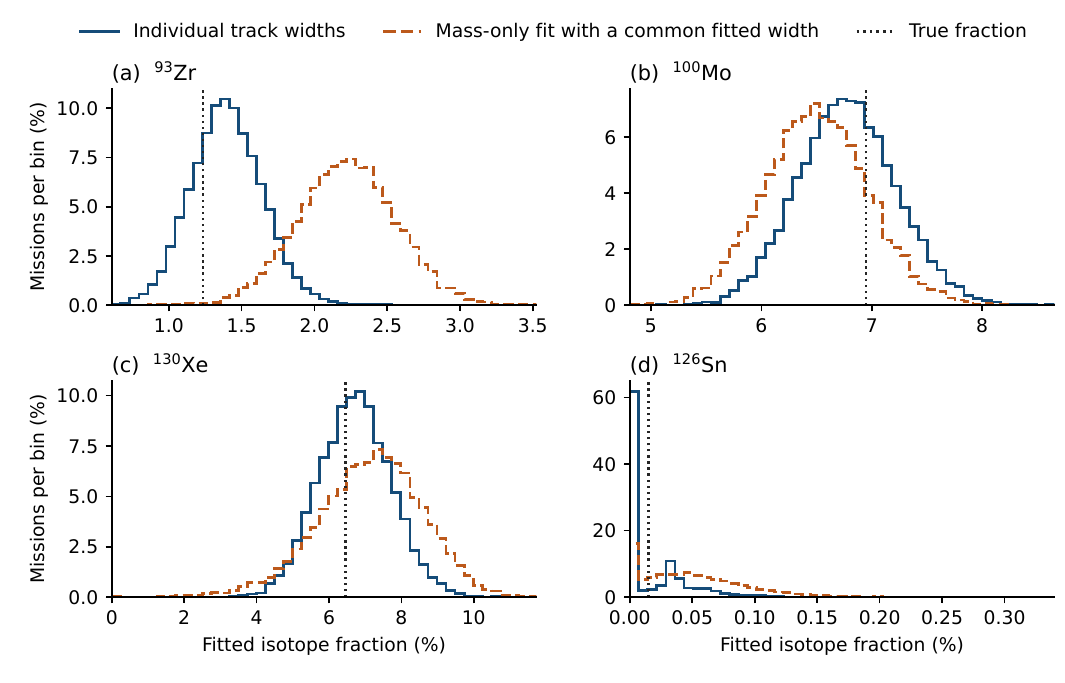}
\caption{Spread of fitted fractions over 10\,000 reference missions for a rare isotope between two stable neighbours ($^{93}$Zr), a well-separated peak ($^{100}$Mo), overlapping Xe peaks ($^{130}$Xe), and radioactive $^{126}$Sn (0.54 expected stops per mission). Solid histograms show the fit using individual track widths. Dashed histograms show the mass-only fit with a common fitted width. The dotted line marks the true isotope fraction. Fits at zero enter the first bin.}
\label{fig:fractions}
\end{figure}

\subsection{Checks on reconstructed fractions}

Figure~\ref{fig:fractions} illustrates how peak separation affects the distribution of fitted fractions over repeated missions. For example, in a reference mission we expect about 3\,397 Mo ions to stop without a nuclear reaction. In each bin of incident energy we take the $^{100}$Mo fraction in the incident Mo flux. Weighting these fractions by the expected number of intact stops of all Mo isotopes in each bin gives 6.95\%. This is the fraction we aim to recover from the masses measured by the telescope. After the stopping-range correction, the fit with individual track widths gives $(6.78\pm0.44)\%$ and the mass-only fit gives $(6.50\pm0.47)\%$, where the uncertainties are standard deviations across missions. The greater overlap in Xe makes this information more valuable. For an expected $^{130}$Xe fraction of 6.45\%, the fit with individual track widths gives $(6.72\pm1.00)\%$, and the mass-only fit gives $(7.13\pm1.45)\%$.

Removing the aluminium window from the simulation shifts the isotope ratios we checked by much less than their statistical uncertainty, whereas neutron loss in silicon has a larger effect because a track can fall under a lighter isotope peak. The shift is largest for the precisely measured $^{68}$Zn/$^{64}$Zn ratio, where omitting neutron losses changes the result by nearly three times the half-width of its central 68\% interval. Only for $^{88}$Sr/$^{86}$Sr does the shift also exceed one such half-width.

Even for a predominantly primary isotope such as $^{100}$Mo, the fraction measured by the telescope depends on the energies of the stopping ions. In the reference interstellar spectrum, secondary isotopes such as $^{93}$Mo account for a growing share of all Mo between 0.3 and 1~GeV per nucleon, so the fraction of $^{100}$Mo falls across this band.

\section{Scientific reach}
\label{sec:science}

\subsection{Fresh r-process enrichment around the second peak}
\label{sec:composition_sensitivity}
Current models indicate that neither ordinary core-collapse supernovae nor thermonuclear supernovae of Type~Ia produce significant amounts of r-process nuclei with mass numbers $A\gtrsim110$ \citep{Desai2022Winds,Keegans2023Ia,WangBurrows2024Yields,Battino2025Ia}. Even when a weak r-process develops in core-collapse models, its products are concentrated near the first peak.

For modest fresh enrichments, replacing a purely protosolar background with the 80:20 mixture shifts each of the ratios studied at $A\gtrsim110$ by less than half its ten-year statistical uncertainty, with one exception. The shift in $^{135}$Cs/$^{133}$Cs is larger because massive stars produce appreciable amounts of $^{135}$Cs.

Pure r-process ejecta contain the isotopes of a given element in different proportions from the 80:20 Galactic source mixture, so adding fresh ejecta changes the isotope ratios. For example, ten years after synthesis the $^{124}$Sn/$^{120}$Sn ratio in the adopted ejecta is about six times its value in the source mixture, and $^{142}$Ce/$^{140}$Ce is higher by a factor of about three. At that age, nearly all nuclei at mass numbers 126 and 129 are still $^{126}$Sn and $^{129}$I, respectively. Their stable daughters $^{126}$Te and $^{129}$Xe are therefore scarce, making the contrast with the source mixture even larger for $^{130}$Te/$^{126}$Te and $^{136}$Xe/$^{129}$Xe \citep[Table~26]{Sprouse2022}.

In the reference LIS at 750~MeV per nucleon, let $J_{Z,A}$ be the flux of isotope $(Z,A)$ and $J^{\rm sec}_{Z,A}$ the part produced during propagation by fragmentation or radioactive decay. We quote this contribution as a fraction of the isotope flux and of the elemental flux, respectively,
\begin{equation}
 s^{\rm iso}_{Z,A}=\frac{J^{\rm sec}_{Z,A}}{J_{Z,A}},
 \qquad
 s^{\rm elem}_{Z,A}=\frac{J^{\rm sec}_{Z,A}}{\sum_{A'}J_{Z,A'}} .
 \label{eq:secondary_shares}
\end{equation}

\textit{Predominantly primary pairs.} When both isotopes come mainly from the source, their ratio is less sensitive to the uncertain yields of interstellar fragments and transport models. With the kinetic-energy spectrum and prompt acceleration, an increase in $^{130}$Te/$^{126}$Te is detectable when fresh ejecta supply 9\% of the local Te (Table~\ref{tab:secondary_pairs}). During a 1~Myr wait, decay of $^{126}$Sn adds $^{126}$Te and brings the ratio closer to its Galactic value, so the detectable fraction rises to 18\%. The smaller Te sample under the momentum spectrum requires a larger admixture at either age.

In xenon, fresh material raises $^{136}$Xe/$^{132}$Xe for either acceleration history. Two other pairs, $^{130}$Te/$^{128}$Te and $^{136}$Xe/$^{134}$Xe, change little because the adopted ejecta contain these isotopes in nearly Galactic proportions. Several types of source may contribute to the solar r-process pattern, so a sizeable shift in either ratio could be an indirect sign of recent enrichment by a source with different relative yields.

On the light side of the peak, fresh material raises the ratio of the two stable antimony isotopes, $^{123}$Sb/$^{121}$Sb. Its measurement could establish whether the elemental Sb excess inferred by SuperTIGER is accompanied by the predicted enhancement of $^{123}$Sb. On the heavy side, $^{142}$Ce/$^{140}$Ce also retains a source signature at either age.

\textit{Pairs with appreciable secondary production.} If heavier nuclei supply a substantial part of either isotope in transit, the ratio can still reveal an anomaly, but tracing it to the source depends more strongly on transport and the fragmentation cross sections. When the ratio varies appreciably with energy in the LIS, interpreting a stopping-ion measurement also requires the shape of the incident spectrum.

\begin{figure}[!htbp]
\centering
\includegraphics[width=.95\linewidth]{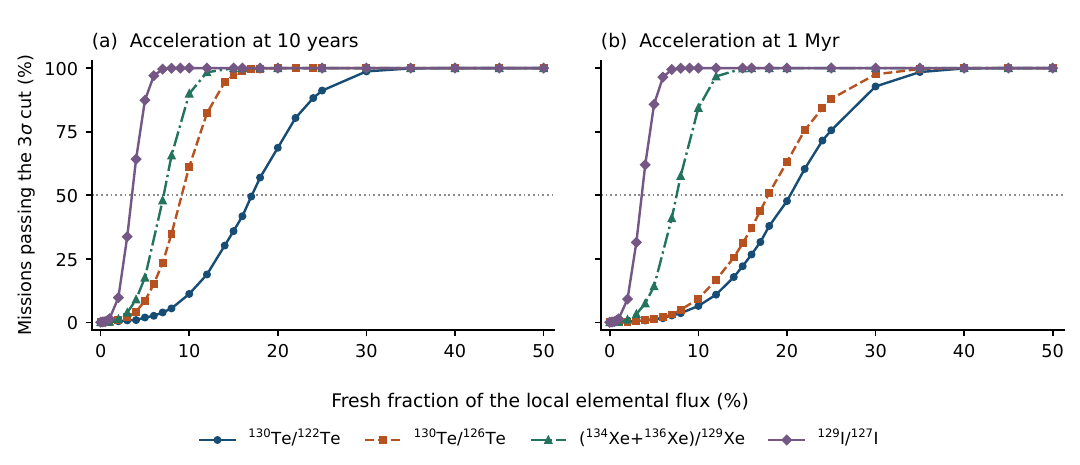}
\caption{Detection of fresh r-process material with Te, Xe and I isotope ratios for acceleration at (a) ten years and (b) one million years after synthesis. Each point gives the fraction of 10\,000 missions passing the one-sided $3\sigma$ cut using individual track widths. For Xe we sum the fitted $^{134}$Xe and $^{136}$Xe fractions in each mission and compare the sum with $^{129}$Xe. The horizontal line marks 50\% detection probability.}
\label{fig:enrichment_power}
\end{figure}

In our transport model, most Galactic $^{126}$Te comes from the source, whereas fragmentation of heavier nuclei supplies most of the $^{122}$Te. Measuring $^{130}$Te relative to both isotopes would test whether both ratios are consistent with our model of the nearby source and Galactic transport (Fig.~\ref{fig:enrichment_power}).

In xenon, about half of the Galactic $^{130}$Xe forms in transit. The $\beta^-$-decay chain at mass 130 ends at $^{130}$Te, leaving no direct r-process yield of $^{130}$Xe \citep[Fig.~1]{Reifarth2004Xe}. The adopted ejecta therefore raise $^{136}$Xe/$^{130}$Xe more strongly than $^{136}$Xe/$^{132}$Xe, but the larger statistical uncertainty of the ratio to $^{130}$Xe brings the two detection thresholds close together. Comparison with $^{129}$Xe instead probes how much $^{129}$I has decayed (Sect.~\ref{sec:live_second_peak}).

On the light side of the peak, even a modest fresh admixture gives a measurable increase in $^{124}$Sn/$^{120}$Sn, but a substantial part of the Galactic $^{120}$Sn forms during propagation, making the ratio harder to interpret.

\begin{table}[!htbp]
\centering
\caption{Isotope ratios around and beyond the second r-process peak and fresh fractions detectable for acceleration at 10~yr or 1~Myr after synthesis. For the 80:20 reference mixture we give the ratio at injection and at the telescope entrance (450~MeV per nucleon), followed by the fitted ratio for the full stopping sample.}
\label{tab:secondary_pairs}
\small
\newcommand{\forecastrows}{%
\isotope{124}{Sn}/\isotope{120}{Sn} & 8.1/\textit{27.4} & 0.16/4.0 & $0.169\to 0.138$ & $0.142\,[0.124,0.16]$ & 12.6 & 0.66 & 4.7/5.0 & 3.6/4.0 \\
\isotope{123}{Sb}/\isotope{121}{Sb} & 7.9/\textit{19.0} & 2.8/10.3 & $0.736\to 0.653$ & $0.64\,[0.605,0.675]$ & 5.5 & 0.84 & 18/19 & 18/19 \\
\isotope{130}{Te}/\isotope{122}{Te} & 0.48/\textbf{83.0} & 0.091/7.5 & $12.4\to 2.23$ & $2.33\,[2.12,2.57]$ & 9.7 & 0.71 & 17/20 & 20/23 \\
\isotope{130}{Te}/\isotope{126}{Te} & 0.48/\textit{16.9} & 0.091/2.2 & $1.74\to 1.49$ & $1.49\,[1.39,1.61]$ & 7.3 & 0.71 & 9/10 & 18/19 \\
\isotope{130}{Te}/\isotope{128}{Te} & 0.48/4.5 & 0.091/0.84 & $1.06\to 1.04$ & $1.02\,[0.964,1.09]$ & 6.0 & 0.71 & NR/NR & NR/NR \\
\isotope{136}{Xe}/\isotope{130}{Xe} & 0.81/\textbf{50.2} & 0.043/3.3 & $1.63\to 0.87$ & $0.846\,[0.725,1.01]$ & 17.0 & 0.27 & 21/NR & 21/NR \\
\isotope{136}{Xe}/\isotope{132}{Xe} & 0.81/5.9 & 0.043/1.1 & $0.297\to 0.287$ & $0.294\,[0.268,0.32]$ & 8.9 & 0.66 & 22/24 & 22/24 \\
\isotope{136}{Xe}/\isotope{134}{Xe} & 0.81/4.2 & 0.043/0.29 & $0.808\to 0.785$ & $0.79\,[0.709,0.877]$ & 10.6 & 0.21 & NR/NR & NR/NR \\
\isotope{135}{Ba}/\isotope{138}{Ba} & \textbf{61.7}/0.55 & 6.4/0.26 & $0.0835\to 0.205$ & $0.2\,[0.174,0.227]$ & 13.3 & 2.24 & NR/NR & 19/24 \\
\isotope{142}{Ce}/\isotope{140}{Ce} & 3.2/\textit{15.6} & 0.2/8.8 & $0.122\to 0.109$ & $0.11\,[0.0902,0.132]$ & 19.0 & 3.03 & 13/17 & 13/17 \\
\isotope{150}{Nd}/\isotope{146}{Nd} & 1.4/3.6 & 0.05/0.43 & $0.305\to 0.302$ & $0.302\,[0.233,0.389]$ & 25.7 & 0.41 & 41/NR & 41/NR \\
\isotope{150}{Nd}/\isotope{148}{Nd} & 1.4/5.3 & 0.05/0.21 & $0.942\to 0.918$ & $0.904\,[0.652,1.25]$ & 33.3 & 0.17 & NR/NR & NR/NR \\
\isotope{154}{Sm}/\isotope{152}{Sm} & 1.6/6.9 & 0.13/0.71 & $0.85\to 0.821$ & $0.806\,[0.661,0.991]$ & 20.5 & 0.36 & NR/NR & NR/NR \\
}

\setlength{\tabcolsep}{2.8pt}
\resizebox{\linewidth}{!}{%
\begin{tabular}{@{}lrrrrrrrr@{}}
\toprule
& \multicolumn{2}{c}{Secondary $a/b$ (\%)} & \multicolumn{2}{c}{Ratio $R=f_a/f_b$} & Error (\%) & Bias & \multicolumn{2}{c}{Fresh threshold (\%)}\\
\cmidrule(lr){2-3}\cmidrule(lr){4-5}\cmidrule(l){8-9}
Pair & Isotope & Element & Source $\to$ L1 & $R_{50}\,[R_{16},R_{84}]$ & $h_{68}/R_{50}$ & (p.p.) & 10 yr & 1 Myr\\
\midrule
\forecastrows
\bottomrule
\end{tabular}}\par
\vspace{2pt}
\begin{minipage}{.96\linewidth}\footnotesize
Secondary shares (Eq.~\ref{eq:secondary_shares}) are listed for the numerator and denominator in that order. Isotope shares from 10\% to below 50\% are italic and those of at least 50\% are bold. The percentiles come from 10\,000 fits with individual track widths, with $h_{68}=(R_{84}-R_{16})/2$. Bias is the larger absolute bias of the two fitted fractions. Thresholds are fresh fractions of the elemental LIS integrated over 1--100~GeV per nucleon. The two entries use individual track widths and a common fitted width, respectively. NR = threshold not reached over the range of enrichments tested.
\end{minipage}
\end{table}

\subsection{Radioactive nuclei and their daughters in fresh ejecta}
\label{sec:live_second_peak}

Isotope ratios can trace both the radioactive nuclei that survive in fresh ejecta and the daughters that accumulate at the same mass number. Near the second peak we trace the parents with $^{126}$Sn/$^{124}$Sn, $^{135}$Cs/$^{133}$Cs and $^{129}$I/$^{127}$I, and look for the daughters in Te, Ba and Xe, respectively. With laboratory half-lives of 0.21, 1.46 and 16.1~Myr, respectively \citep{Kondev2026}, the three parents survive in different proportions until observation.

We start with the yields ten years after synthesis \citep[Table~26]{Sprouse2022}. Ejecta can be accelerated promptly, for example at the reverse shock in a magnetar flare outflow \citep{Patel2026}, or swept up later by a supernova shock \citep{DeSereville2024}, although it is uncertain whether enough r-process material would be present in the swept-up gas to give a substantial enrichment. If an original radioactive nucleus waits a further $t_{\rm wait}$ before acceleration and then travels for $t_{\rm flight}$ at Lorentz factor $\gamma$, its survival probability is
\begin{equation}
 S=2^{-(t_{\rm wait}+t_{\rm flight}/\gamma)/t_{1/2}} .
 \label{eq:live_survival}
\end{equation}
We evaluate $\gamma$ at the interstellar energy before solar modulation and adopt an illustrative flight time of 0.15~Myr. Although Galactic fragmentation supplies most of the reference $^{126}$Sn, $^{135}$Cs and $^{129}$I, few such nuclei are expected to stop in the telescope (Table~\ref{tab:live_second_peak}), which favours a search for live parents from a recent source.

\begin{table}[!htbp]
\centering
\caption{Radioactive isotope ratios for a ten-year exposure. The secondary count refers to the radioactive numerator. We give the secondary flux of the live and stable isotopes, respectively, as percentages of each isotope's flux and of the total elemental flux. The thresholds give the fresh fraction detected at $3\sigma$ in half of 10\,000 missions with individual track widths after a 0.15~Myr flight.}
\label{tab:live_second_peak}
\small
\newcommand{\livePairRows}{%
\isotope{126}{Sn}/\isotope{124}{Sn} & 0.211 & 0.54/83 & 0.53 & \textbf{99.7}/8.1 & 0.018/0.16 & 0.4 & NR \\
\isotope{135}{Cs}/\isotope{133}{Cs} & 1.46 & 27/584 & 20 & \textbf{79.5}/\textit{18.3} & 3.5/15.2 & 6 & 8 \\
\isotope{129}{I}/\isotope{127}{I} & 16.14 & 63/1010 & 60 & \textbf{96.6}/\textit{18.9} & 5.8/15.5 & 3.5 & 3.6 \\
}

\setlength{\tabcolsep}{4pt}
\begin{tabular}{@{}l r c r rr rr@{}}
\toprule
 & $t_{1/2}$ & \multicolumn{2}{c}{Reference stops} & \multicolumn{2}{c}{Secondary live/stable (\%)} & \multicolumn{2}{c}{Fresh threshold (\%)}\\
\cmidrule(lr){3-4}\cmidrule(lr){5-6}\cmidrule(l){7-8}
Ratio & (Myr) & Live/stable & Secondary live & Isotope & Element & 10 yr & 1 Myr\\
\midrule
\livePairRows
\bottomrule
\end{tabular}
\end{table}

\textit{Tin and tellurium.} The shortest-lived parent, $^{126}$Sn, feeds stable $^{126}$Te through $^{126}$Sb. For prompt acceleration, the nominal threshold of 0.4\% fresh Sn corresponds to about six true $^{126}$Sn stops, compared with 0.54 in the reference exposure. With so few events, the sensitivity depends on the residual detector background. After a 1~Myr wait only about 4\% of the original $^{126}$Sn survives to acceleration, and the detection probability remains below one half throughout the scan for the same flight time. The $^{126}$Sn/$^{124}$Sn ratio is thus sensitive to decay throughout the interval from synthesis to observation. As the daughter accumulates, the $^{126}$Te fraction in the fresh material approaches its Galactic value, weakening the $^{130}$Te/$^{126}$Te test. At the same fresh Te fraction, $^{130}$Te then accounts for a smaller share of the total Te, so more enrichment is needed to detect a change in $^{130}$Te/$^{122}$Te (Sect.~\ref{sec:composition_sensitivity}).

\textit{Caesium and barium.} A larger fraction of $^{135}$Cs survives the same wait, but enough decays to reverse the shift in $^{135}$Ba/$^{138}$Ba caused by r-process enrichment. Fresh Ba lowers this ratio for prompt acceleration and raises it after a million years. The delayed composition becomes detectable at about 20\% fresh Ba (Table~\ref{tab:daughter_pairs}). For the adopted yields, the detection threshold for $^{135}$Cs/$^{133}$Cs after this delay is about 8\% fresh Cs. Massive stars also produce appreciable amounts of $^{135}$Cs \citep{WoosleyHeger2007}, so an excess in this ratio alone would be difficult to attribute to recent r-process enrichment.

\begin{figure}[!htbp]
\centering
\includegraphics[width=.92\linewidth]{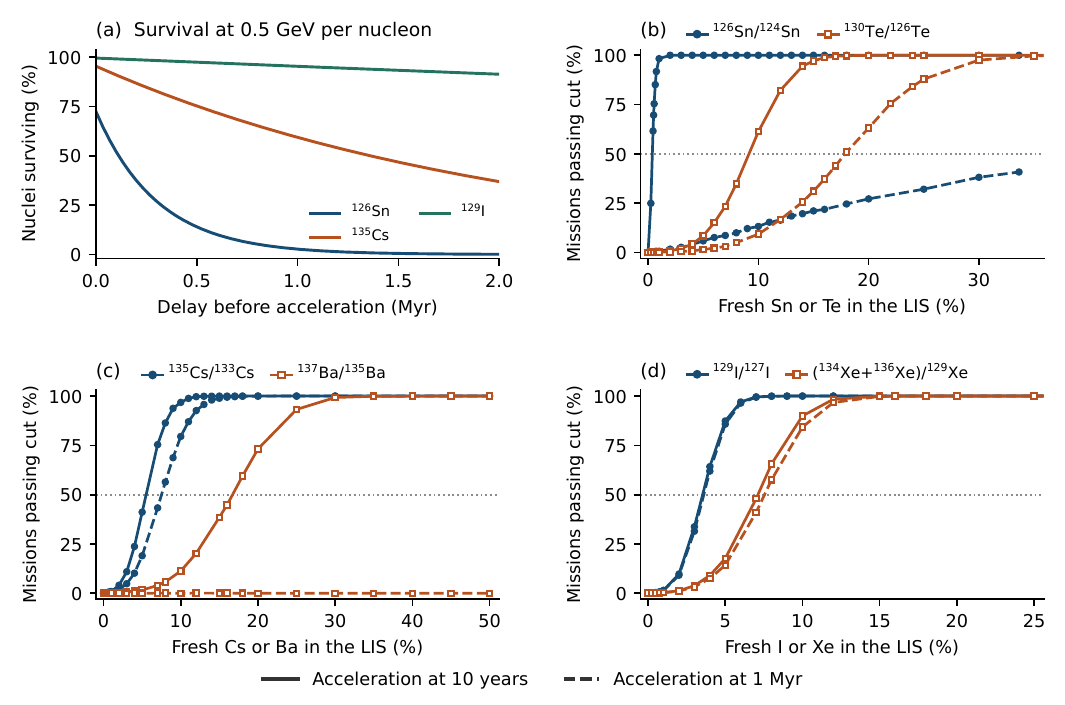}
\caption{(a) Fraction of the original radioactive nuclei surviving the delay before acceleration and 0.15~Myr in flight at 0.5~GeV per nucleon in the LIS. (b)--(d) Fraction of missions detecting a change in an isotope ratio of the parent element (circles) or the stable daughter's element (squares). Each curve gives the one-sided $3\sigma$ test with individual track widths for the fresh fraction of its own element. The dotted line marks 50\% detection probability.}
\label{fig:live_second_peak}
\end{figure}

\textit{Iodine and xenon.} Most freshly synthesized mass~129 is still in $^{129}$I at either age, leaving fresh Xe poor in $^{129}$Xe. Fresh material therefore raises the live iodine ratio together with $^{134}$Xe/$^{129}$Xe and $^{136}$Xe/$^{129}$Xe. Adding the two heavy Xe fractions gives a threshold of about 7\% fresh Xe at either acceleration age (Fig.~\ref{fig:live_second_peak}). The 2~u spacing of the iodine peaks favours their separation, and we expect about 60 secondary $^{129}$I stops. Against this background, the nominal threshold is about 3.5\% fresh iodine for a $^{129}$I/$^{127}$I number ratio of 1.27 in the adopted r-process ejecta.

\begin{table}[!htbp]
\centering
\caption{Ratios containing the stable daughters of $^{126}$Sn, $^{135}$Cs and $^{129}$I. We express each isotope's secondary contribution as a percentage of its total flux and of the elemental flux. The interval spans the 16th to 84th percentiles of 10\,000 reference missions. The thresholds give the fresh fraction of the daughter element detected in half the missions at $3\sigma$. NR = threshold not reached by 50\% enrichment.}
\label{tab:daughter_pairs}
\small
\newcommand{\daughterRows}{%
\isotope{130}{Te}/\isotope{126}{Te} & 0.48/\textit{16.9} & 0.091/2.2 & $1.49\,[1.39,1.61]$ & 9 & 18 \\
\isotope{135}{Ba}/\isotope{138}{Ba} & \textbf{61.7}/0.55 & 6.4/0.26 & $0.2\,[0.174,0.227]$ & NR & 19 \\
\isotope{137}{Ba}/\isotope{135}{Ba} & \textit{36.5}/\textbf{61.7} & 4.2/6.4 & $1.27\,[1.08,1.5]$ & 17 & NR \\
\isotope{134}{Xe}/\isotope{129}{Xe} & 4.2/\textit{22.0} & 0.29/5.0 & $0.326\,[0.299,0.355]$ & 9 & 9 \\
\isotope{136}{Xe}/\isotope{129}{Xe} & 0.81/\textit{22.0} & 0.043/5.0 & $0.257\,[0.235,0.281]$ & 8 & 8 \\
(\isotope{134}{Xe}+\isotope{136}{Xe})/\isotope{129}{Xe} & 2.7/\textit{22.0} & 0.33/5.0 & $0.583\,[0.544,0.626]$ & 7 & 8 \\
}

\setlength{\tabcolsep}{4pt}
\begin{tabular}{@{}l cc c rr@{}}
\toprule
 & \multicolumn{2}{c}{Secondary $a/b$ (\%)} & Reconstructed ratio & \multicolumn{2}{c}{Fresh threshold (\%)}\\
\cmidrule(lr){2-3}\cmidrule(l){5-6}
Ratio & Isotope & Element & $R_{50}\,[R_{16},R_{84}]$ & 10 yr & 1 Myr\\
\midrule
\daughterRows
\bottomrule
\end{tabular}
\end{table}

\subsection{An isotope test of the SuperTIGER elemental excess}
\label{sec:supertiger_test}

Could fresh ejecta account for the SuperTIGER elemental excess without leaving a detectable isotope signature? In Sect.~\ref{sec:composition_sensitivity} we varied the fresh fraction of one element at a time. Here we attribute the excess from In through Cs to r-process ejecta from a recent nearby source. For the ordinary component we set the source abundances of In through Cs by extending the lighter-volatile trend of \citet[Fig.~10]{Osborn2026} to the elemental abundances in our 80:20 mixture. We fit the fresh contribution of each of the seven elements together with the remaining Galactic injections. The yields of \citet[Table~26]{Sprouse2022} give the isotope proportions at acceleration. After decay in flight, the ordinary and fresh components together must account for the elemental intensities over the interstellar band defined in Sect.~\ref{sec:incident_elemental_spectra}.

The central source abundances inferred by SuperTIGER are about six times the values extrapolated from the lighter volatile elements for Te and Xe, and about twelve times the extrapolated value for iodine \citep[Fig.~10]{Osborn2026}. If nearby ejecta account for the full excess, the fit assigns about three fifths of Te and Xe and two thirds of iodine to this source in the local interstellar flux integrated over 1--100~GeV per nucleon. Table~\ref{tab:supertiger_ratios} shows how the same elemental excess would appear in the isotope measurements.

\begin{table}[!htbp]
\centering
\setlength{\belowcaptionskip}{4pt}
\caption{Reconstructed isotope ratios for the Galactic background alone and with nearby ejecta fitted to the SuperTIGER excess. The enriched cases assume acceleration 10~yr or 1~Myr after synthesis and a flight of 0.15~Myr. Entries give the median and central 68\% interval in 10\,000 ten-year missions using individual track widths and the stopping-range correction.}
\label{tab:supertiger_ratios}
\small
\newcommand{\superTigerRows}{%
$^{126}$Sn/$^{124}$Sn & $0\,[0,0.019]$ & $1.53\,[1.43,1.63]$ & $0.059\,[0.048,0.071]$ \\
$^{123}$Sb/$^{121}$Sb & $0.64\,[0.61,0.68]$ & $1.23\,[1.17,1.29]$ & $1.23\,[1.17,1.29]$ \\
$^{130}$Te/$^{122}$Te & $2.33\,[2.12,2.57]$ & $10\,[8.76,12]$ & $9.78\,[8.57,11]$ \\
$^{130}$Te/$^{126}$Te & $1.49\,[1.39,1.61]$ & $3.36\,[3.12,3.63]$ & $2.77\,[2.59,2.97]$ \\
$^{129}$I/$^{127}$I & $0.063\,[0.053,0.072]$ & $0.87\,[0.82,0.93]$ & $0.84\,[0.79,0.89]$ \\
$^{136}$Xe/$^{129}$Xe & $0.26\,[0.24,0.28]$ & $1.84\,[1.66,2.06]$ & $1.48\,[1.35,1.64]$ \\
$^{135}$Cs/$^{133}$Cs & $0.046\,[0.035,0.058]$ & $0.59\,[0.54,0.65]$ & $0.39\,[0.36,0.43]$ \\
$^{135}$Ba/$^{138}$Ba & $0.2\,[0.17,0.23]$ & $0.21\,[0.18,0.24]$ & $0.2\,[0.18,0.23]$ \\
}
\newcommand{\superTigerMomentumRows}{%
$^{126}$Sn/$^{124}$Sn & $0\,[0,0.031]$ & $1.51\,[1.36,1.69]$ & $0.058\,[0.04,0.079]$ \\
$^{123}$Sb/$^{121}$Sb & $0.62\,[0.57,0.67]$ & $1.17\,[1.08,1.27]$ & $1.17\,[1.08,1.26]$ \\
$^{130}$Te/$^{122}$Te & $1.91\,[1.66,2.21]$ & $7.00\,[5.82,8.68]$ & $6.80\,[5.65,8.44]$ \\
$^{130}$Te/$^{126}$Te & $1.42\,[1.28,1.60]$ & $3.28\,[2.91,3.73]$ & $2.64\,[2.37,2.94]$ \\
$^{129}$I/$^{127}$I & $0.069\,[0.054,0.084]$ & $0.8\,[0.72,0.88]$ & $0.77\,[0.7,0.85]$ \\
$^{136}$Xe/$^{129}$Xe & $0.24\,[0.21,0.27]$ & $1.40\,[1.20,1.65]$ & $1.17\,[1.01,1.37]$ \\
$^{135}$Cs/$^{133}$Cs & $0.048\,[0.032,0.067]$ & $0.55\,[0.47,0.63]$ & $0.37\,[0.31,0.43]$ \\
$^{135}$Ba/$^{138}$Ba & $0.23\,[0.19,0.27]$ & $0.24\,[0.2,0.29]$ & $0.23\,[0.19,0.27]$ \\
}

\setlength{\tabcolsep}{3pt}
\begin{tabular}{@{}lccc@{}}
\toprule
Pair & Galactic background & 10 yr & 1 Myr\\
\midrule
\multicolumn{4}{@{}l}{\textit{Kinetic-energy law}, $\mathrm{d}N/\mathrm{d}T\propto T^{-2.4}$}\\[2pt]
\superTigerRows
\midrule
\multicolumn{4}{@{}l}{\textit{Momentum law}, $\mathrm{d}N/\mathrm{d}p_n\propto p_n^{-2.3}$}\\[2pt]
\superTigerMomentumRows
\bottomrule
\end{tabular}
\end{table}

Decay in flight contributes to the elemental fluxes. For prompt acceleration, nuclei accelerated as Sn or Sb supply about 10\% of the local interstellar Te at 750~MeV per nucleon. At the same energy, Cs decay supplies 5--6\% of the Ba even though we inject no fresh Ba directly.

For antimony, the nearby source supplies more than four fifths of the local interstellar flux in the normalization band, enough for $^{123}$Sb to overtake $^{121}$Sb as the more abundant stable isotope. At both acceleration ages, the Sb, Te, I, Xe and Cs ratios in Table~\ref{tab:supertiger_ratios} each distinguish the enriched composition from the nominal Galactic background at $3\sigma$ in virtually all simulated missions.

Distinguishing prompt from delayed acceleration requires an isotope whose abundance changes appreciably during the wait. The clearest case is $^{126}$Sn/$^{124}$Sn, whose median fitted value falls from about 1.5 for prompt acceleration to 0.059 after a million years. For $^{135}$Cs/$^{133}$Cs the change with age is smaller. The small amount of Ba supplied by Cs decay gives little age sensitivity in $^{135}$Ba/$^{138}$Ba.

\subsection{Testing the massive-star contribution with isotopes from Zn to Mo}
\label{sec:lighter_mixture}

Through Zr, the SuperTIGER elemental abundances are consistent with preferential injection of refractory material \citep{Murphy2016}. The CRIS isotope measurements from Cu to Sr show no clear r-process enhancement, although the heaviest elements in that sample had few counts \citep{Binns2022}. We use the ratios from Zn to Mo to estimate how much massive-star material the Galactic source contains and how sensitive that estimate is to the yields of neutrino-driven winds.

\textit{Predominantly primary pairs.} When little of either isotope forms during propagation, the inferred source ratio depends less on the fragment yields and the transport model. Two such ratios, $^{76}$Ge/$^{74}$Ge and $^{82}$Se/$^{80}$Se, fall as massive-star ejecta replace protosolar material, and the winds tested here change them only slightly at the source. With the adopted stellar yields, the median $^{76}$Ge/$^{74}$Ge measurement constrains a 20\% ejecta fraction to 18--23\%.

The predominantly primary pairs $^{92}$Zr/$^{94}$Zr, $^{96}$Zr/$^{94}$Zr and $^{100}$Mo/$^{98}$Mo are more sensitive to the wind yields. The outflows of \citet{Farouqi2009} can change both Zr ratios appreciably at injection and raise $^{100}$Mo/$^{98}$Mo, making the ejecta fraction harder to infer from these pairs alone. If Ge or Se constrains that fraction independently, the Zr and Mo ratios can in turn constrain the isotope yields of neutrino-driven winds and hot supernova ejecta.

\textit{Pairs with appreciable secondary production.} For these pairs, inferring a source ratio requires an estimate of the contribution produced in transit. The $^{73}$Ge/$^{72}$Ge and $^{82}$Se/$^{76}$Se ratios complement the predominantly primary pairs of the same elements. Increasing the stellar fraction raises $^{73}$Ge/$^{72}$Ge while lowering $^{76}$Ge/$^{74}$Ge. In Se, both ratios fall, but the link to the source is less direct for $^{82}$Se/$^{76}$Se because most of the reference $^{76}$Se forms in transit. This ratio is also more sensitive to the wind yields.

Near the closed neutron shell $N=50$, increasing the massive-star fraction raises $^{86}$Kr/$^{84}$Kr and lowers $^{88}$Sr/$^{86}$Sr in the adopted stellar yields, but the winds of \citet{Farouqi2009} enhance both $^{86}$Kr and $^{88}$Sr. These winds reinforce the increase in the Kr ratio and counteract the decrease in the Sr ratio. Table~\ref{tab:light_ratios} gives the precision of the ratios at the telescope and their sensitivity to winds at the source.

\begin{table}[!htbp]
\centering
\caption{Isotope ratios at the telescope for the 80:20 reference mixture from Zn to Mo. The median and central 68\% interval come from 10\,000 missions fitted with individual track widths.}
\label{tab:light_ratios}
\small
\newcommand{\lightratiorows}{%
\isotope{68}{Zn}/\isotope{64}{Zn} & \dots & \dots & 0.3366 & $0.332\,[0.3304,0.3336]$ & --- & Large \\
\isotope{73}{Ge}/\isotope{72}{Ge} & \textit{24.9}/\textit{21.0} & 3.0/5.4 & 0.486 & $0.49\,[0.48,0.499]$ & 15--28 & Moderate \\
\isotope{76}{Ge}/\isotope{74}{Ge} & 3.1/5.4 & 0.094/1.4 & 0.119 & $0.12\,[0.116,0.123]$ & 18--23 & Small \\
\isotope{82}{Se}/\isotope{76}{Se} & 2.2/\textbf{54.1} & 0.068/9.6 & 0.216 & $0.209\,[0.2,0.218]$ & 17--24 & Large \\
\isotope{82}{Se}/\isotope{80}{Se} & 2.2/2.6 & 0.068/0.66 & 0.126 & $0.127\,[0.121,0.132]$ & 16--26 & Small \\
\isotope{86}{Kr}/\isotope{84}{Kr} & 4.1/\textit{18.8} & 0.48/5.3 & 0.443 & $0.442\,[0.428,0.457]$ & 17--24 & Large \\
\isotope{88}{Sr}/\isotope{86}{Sr} & 6.1/\textit{43.3} & 3.6/7.1 & 3.95 & $3.78\,[3.69,3.87]$ & 16--24 & Large \\
\isotope{92}{Zr}/\isotope{94}{Zr} & \textit{11.2}/1.8 & 1.7/0.23 & 1.11 & $1.12\,[1.06,1.17]$ & --- & Large \\
\isotope{96}{Zr}/\isotope{94}{Zr} & 2.1/1.8 & 0.05/0.23 & 0.194 & $0.194\,[0.178,0.211]$ & --- & Large \\
\isotope{100}{Mo}/\isotope{98}{Mo} & 1.7/3.3 & 0.096/0.53 & 0.377 & $0.376\,[0.346,0.408]$ & --- & Large \\
}

\setlength{\tabcolsep}{2.5pt}
\resizebox{\linewidth}{!}{%
\begin{tabular}{@{}lrrrrrc@{}}
\toprule
& \multicolumn{2}{c}{Secondary $a/b$ (\%)} & \multicolumn{2}{c}{Ratio $R=f_a/f_b$}
& Ejecta (\%) & Wind effect\\
\cmidrule(lr){2-3}\cmidrule(lr){4-5}
Pair & Isotope & Element & True & $R_{50}\,[R_{16},R_{84}]$ & 68\% interval & at source\\
\midrule
\lightratiorows
\bottomrule
\end{tabular}}\par
\vspace{2pt}
\begin{minipage}{.96\linewidth}\footnotesize
The ejecta interval gives the range of massive-star mass fractions consistent with the median measurement for the 80:20 mixture, using the adopted stellar yields. Zn is fixed to CRIS. Small, moderate and large denote shifts below 5\%, from 5\% to below 20\%, and at least 20\%, respectively. We use the largest absolute percentage change in the 80:20 source ratio upon adding the winds of \citet{Farouqi2009} or the hot ejecta of \citet{WangBurrows2024Yields}.
\end{minipage}
\end{table}

\subsection{Sensitivity of the isotope ratios to Galactic transport}
\label{sec:transport_sensitivity}

How much of an apparent isotope excess could arise from uncertainty in Galactic transport? We repeated the leaky-box calculation 10\,000 times, varying the escape grammage normalization, the gas density, the electron attachment and stripping cross sections and the partial fragment production cross sections. We drew the scale factors uniformly in logarithm between one half and two and refitted the Galactic source abundances to the same elemental fluxes in each trial (\ref{app:propagation_sensitivity}).

\begin{figure}[!htbp]
\centering
\includegraphics[width=.98\linewidth]{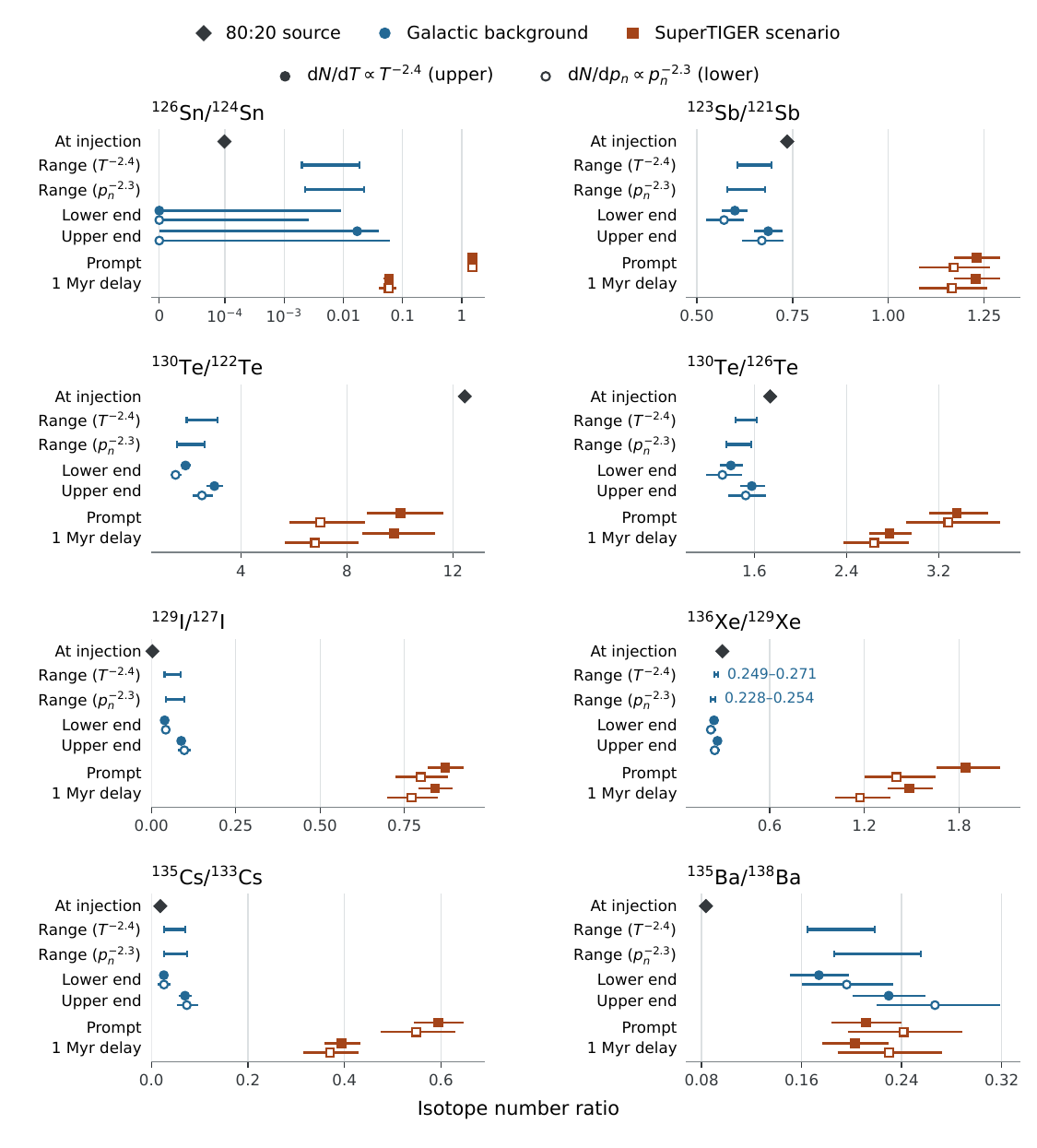}
\caption{Isotope ratios near the second peak. The diamond gives the common 80:20 Galactic source ratio. The two \emph{Range} rows give the minimum and maximum expected Galactic background for each injection spectrum. Circles show the median fits for the models at these limits, and orange squares show the medians for the SuperTIGER scenarios with nominal transport. Filled symbols (upper) denote the kinetic-energy law and open symbols (lower) the momentum law. Thin lines through the symbols enclose the central 68\% of the fitted ratios. The Sn axis is linear below $10^{-4}$ and logarithmic above.}
\label{fig:transport_second_peak}
\end{figure}

\begin{figure}[!htbp]
\centering
\includegraphics[width=\linewidth]{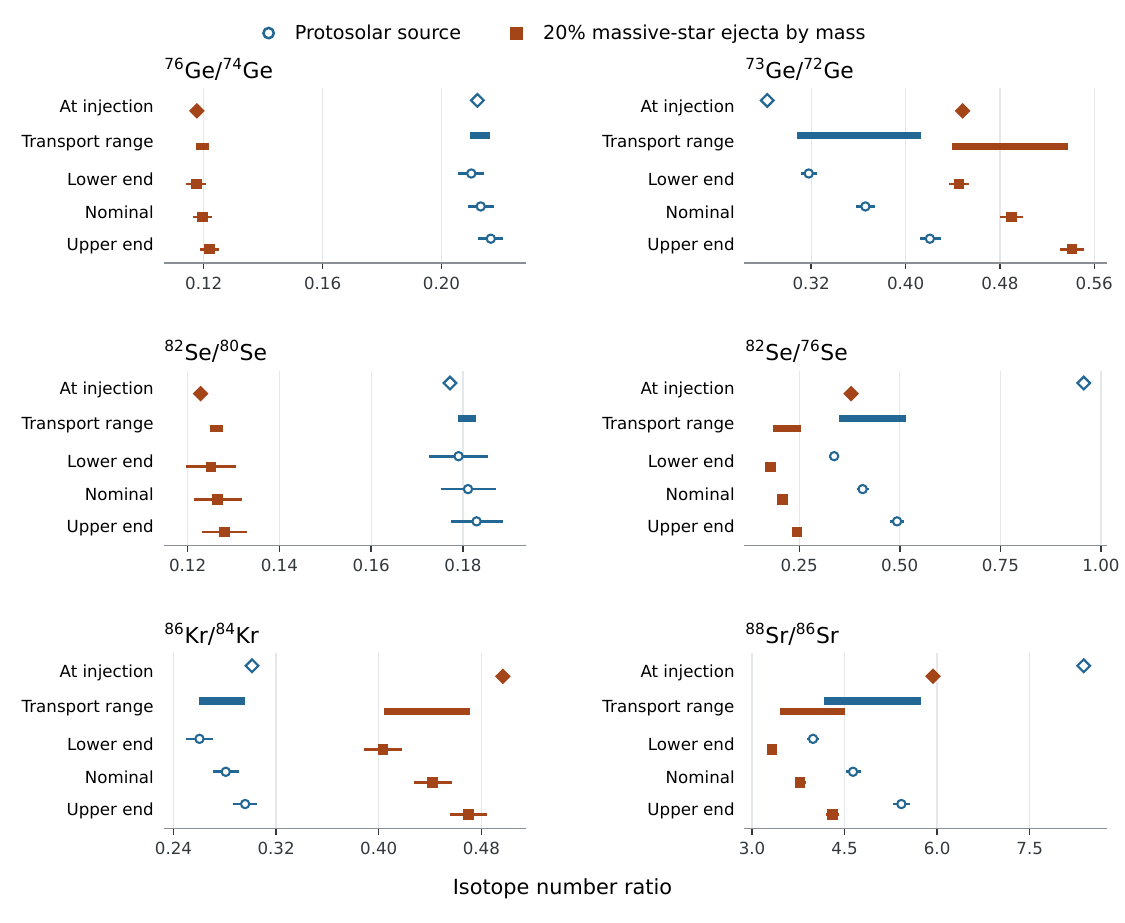}
\caption{Isotope ratios for a purely protosolar source (blue) and a source with 20\% massive-star ejecta by mass (orange), for the kinetic-energy injection spectrum. Diamonds give the ratios at injection. Each bar spans the expected ratios at the telescope for that mixture. The three rows below give the median fitted ratios for the model at its lower limit, for nominal transport and for the model at its upper limit. Thin lines enclose the central 68\% of the fitted ratios.}
\label{fig:transport_stellar_mixture}
\end{figure}

In Figs.~\ref{fig:transport_second_peak} and~\ref{fig:transport_stellar_mixture}, the diamonds give the isotope ratios at injection, while the range bars run from the lowest to the highest ratio expected at the telescope across the transport trials. For the models that give these limits, the rows labelled \emph{Lower end} and \emph{Upper end} show the median ratio reconstructed in 10\,000 simulated ten-year missions, with thin lines enclosing the central 68\% of the fits. With very few events the median can differ appreciably from the corresponding end of the bar. For example, the model at the lower limit of $^{126}$Sn/$^{124}$Sn predicts fewer than one $^{126}$Sn stop per mission, and the median fitted ratio is zero.

\textit{The second r-process peak.} Figure~\ref{fig:transport_second_peak} compares the Galactic 80:20 background (blue) with the composition predicted if fresh ejecta supply the full SuperTIGER excess (orange). For $^{130}$Te/$^{122}$Te, fragmentation supplies most of the Galactic $^{122}$Te and brings the ratio down from about 12 at injection to 1.6--3.1 at the telescope. Adding fresh ejecta raises the median measurement to about 10 for the kinetic-energy spectrum and 7 for the momentum spectrum. Even against the highest Galactic background found for each pair, the Sb, I, Xe and Cs ratios in the figure reveal the excess at $3\sigma$ in more than 99\% of missions at both acceleration ages. For $^{135}$Ba/$^{138}$Ba, the range of Galactic backgrounds already spans the median ratios predicted at both ages, since decay of fresh Cs adds little to the total Ba flux.

\textit{Massive-star ejecta at lower $Z$.} For the adopted stellar yields, the Ge and Se pairs dominated by primary nuclei preserve the difference between a purely protosolar source and one containing 20\% massive-star ejecta (Fig.~\ref{fig:transport_stellar_mixture}). Even for the two transport models that bring the predictions closest together, $^{76}$Ge/$^{74}$Ge distinguishes the mixtures at $3\sigma$ in every simulated mission. For $^{73}$Ge/$^{72}$Ge the two ranges nearly meet, and even with the kinetic-energy spectrum only 34\% of missions distinguish the mixtures in this comparison. With the smaller sample of stops from the momentum spectrum, the separation remains clear for $^{86}$Kr/$^{84}$Kr and $^{82}$Se/$^{80}$Se, but replacing $^{80}$Se with the largely secondary $^{76}$Se reduces the detection probability from 99\% to 75\%. For $^{88}$Sr/$^{86}$Sr the two transport ranges overlap, so either source composition can give the same ratio at the telescope.

\newpage

\section{Conclusion}
\label{sec:discussion}

If recent ejecta account for the SuperTIGER excess and have the isotope composition adopted here, the proposed telescope should see the enrichment in several elements at once. Even the largest Galactic background found for each pair leaves a clear $3\sigma$ excess in tellurium and in the iodine and xenon ratios in Fig.~\ref{fig:transport_second_peak}. The same ejecta would hardly change $^{130}$Te/$^{128}$Te or $^{136}$Xe/$^{134}$Xe, since the two isotopes in each pair are almost entirely of r-process origin \citep{Prantzos2020} and their relative yields in our model are close to the Galactic ratios. Even without fresh r-process enrichment, a ten-year mission could measure these ratios with relative uncertainties of 6.0\% and 10.6\%, respectively, compared with 33\% for $^{150}$Nd/$^{148}$Nd and 20\% for $^{154}$Sm/$^{152}$Sm (Table~\ref{tab:secondary_pairs}). The Te and Xe pairs would therefore give the tightest constraints of the four on the relative r-process yields of the nearby source.

TIGERISS could independently confirm the elemental excess \citep{Rauch2024}, but elemental abundances alone leave open whether the source material is enriched or the heavy volatiles are preferentially injected. A predominantly primary pair such as $^{123}$Sb/$^{121}$Sb can distinguish these possibilities because a common injection efficiency preserves the source ratio, whereas adding the adopted r-process ejecta makes $^{123}$Sb the more abundant isotope at the telescope.

A longer delay between synthesis and acceleration leaves less $^{126}$Sn and more of its stable daughter $^{126}$Te, so both $^{126}$Sn/$^{124}$Sn and $^{130}$Te/$^{126}$Te decrease. Measuring the two ratios together could therefore help estimate how long ago the event responsible for the r-process enrichment occurred (Table~\ref{tab:supertiger_ratios}).

The momentum spectrum gives fewer stopping ions and raises the threshold for a small admixture, but the contribution required by SuperTIGER remains detectable. Testing our assumption that nearby ejecta of all energies fill the same volume requires following nuclei from sources of different ages and distances through a model of the Local Bubble in which diffusion varies with position and rigidity. Different classes of sources may also produce different isotope mixtures near the second peak. Measuring several ratios together would make a substantial contribution from such a source harder to miss, even if individual ratios respond more weakly than we predict.

At lower charges, $^{76}$Ge/$^{74}$Ge and $^{82}$Se/$^{80}$Se could constrain the massive-star contribution to the material normally accelerated in the Galaxy. With the adopted stellar yields, these ratios distinguish a 20\% admixture of massive-star ejecta by mass from a purely protosolar source. The more wind-sensitive Zr and Mo ratios could then constrain the isotope yields of neutrino-driven outflows.

\appendix
\counterwithin*{table}{section}
\renewcommand{\theHtable}{appendix.\Alph{section}.\arabic{table}}
\section{From source abundances to interstellar isotope spectra}
\label{app:lis}

\subsubsection*{Galactic transport}
The Galactic source supplies nuclei continuously. Its isotope abundances at injection are those of the adopted mixture of protosolar material and massive-star ejecta, after 1~Myr of decay in the neutral ejecta \citep{Kondev2026}. We express the injection rate per unit kinetic energy per nucleon, $Q_T=\mathrm{d}N/\mathrm{d}T$. The kinetic-energy and momentum laws of Sect.~\ref{sec:incident_elemental_spectra} then give, respectively,
\begin{equation}
 Q_T(T)\propto T^{-2.4}
 \qquad\hbox{and}\qquad
 Q_T(T)\propto p_n^{-2.3}\frac{\mathrm{d}p_n}{\mathrm{d}T}
              =\frac{p_n^{-2.3}}{\beta c},
 \qquad p_n c=\sqrt{T(T+2m_{\rm u}c^2)} .
\end{equation}
Here $\beta c$ is the ion speed. We set the lower injection energy to 100~MeV per nucleon in both calculations so that changing the power law tests the spectral shape alone.

In the steady leaky box an ion slows through ionization until it escapes, fragments or decays. Fragments retain the parent's kinetic energy per nucleon. For rigidity $R=(A/Z)p_nc/e$, the escape grammage and the corresponding mean residence time are \citep[Eq.~5]{Yanasak2001}
\begin{equation}
 X_{\rm esc}=\frac{26.7\,\beta}{(\beta R/1\,\mathrm{GV})^{0.58}
                   +(\beta R/1.4\,\mathrm{GV})^{-1.4}}\,\mathrm{g\,cm}^{-2},
 \qquad \tau_{\rm esc}=\frac{X_{\rm esc}}{\rho\beta c}.
\end{equation}
We use the nuclear charge $Z$ for escape and ionization losses. The gas contains $n_{\rm H}=0.34\,\mathrm{cm}^{-3}$ hydrogen nuclei, of which 10\% are ionized. With a helium abundance $y=n_{\rm He}/n_{\rm H}=0.10$, its mass density is $\rho=(1+4y)m_{\rm u}n_{\rm H}$.

For a projectile $i$, the Glauber--Gribov inelastic cross sections on H and He \citep{Grichine2009,Allison2016} give the collision rate per unit grammage, $\kappa_i$. We obtain the production rate of fragment $j$ by multiplying by the HEIR yield per collision on hydrogen, $\mu_{ij}^{\rm H}$ \citep{Fleming2018},
\begin{equation}
 \kappa_i(T)=\frac{\sigma_i^{\rm H}(T)+y\,\sigma_i^{\rm He}(T)}{(1+4y)m_{\rm u}},
 \qquad \kappa_{i\to j}(T)=\mu_{ij}^{\rm H}(T)\,\kappa_i(T).
\end{equation}
The net destruction rate per unit grammage is $(1-\mu_{ii}^{\rm H})\kappa_i$. Above 1~GeV per nucleon we keep the yields from the last HEIR energy bin. To find how much of an isotope is secondary, we repeat the calculation with the same losses for injected nuclei but without secondary production. The difference between the two intensities is the contribution from fragmentation and radioactive parents. In our leaky-box calculation, secondary production alone can exceed the target flux of Pd, Ag, Cd, Pm, Tb, Ho or Lu even with zero primary injection of the element in question.

\subsubsection*{Radioactive nuclei}
Because stripping can prolong the life of an electron-capture parent, we follow bare and one-electron ions separately up to 2~GeV per nucleon, using the GLOBAL attachment and stripping cross sections on neutral hydrogen \citep{Scheidenberger1998Global}. Above this energy we treat the ions as bare. For one-electron ions we derive the capture rate from neutral-atom decay data and divide it by the Lorentz factor. Bare ions cannot undergo orbital electron capture but can still emit a positron if energetically allowed.

We propagate stable nuclei, radionuclides with neutral-atom half-lives above $10^4$~yr and electron-capture parents that survive stripping. Short-lived intermediates feed their daughters promptly. The bound-state $\beta^-$ decays of bare $^{205}$Tl, $^{187}$Re, $^{163}$Dy and $^{193}$Ir are treated as prompt \citep{Sidhu2024Tl,Bosch1996Re,Jung1992Dy,Choudhary2026Ir}.

\subsubsection*{Nearby ejecta and individual-element scans}
We start with the abundances ten years after synthesis from \citet[Table~26]{Sprouse2022}. For delayed acceleration we first evolve the neutral ejecta to an age of 1~Myr. After acceleration we follow the decay chains for 0.15~Myr, with $n_{\rm H\,I}=0.01\,\mathrm{cm}^{-3}$ for charge exchange in the Local Bubble \citep{Youngblood2025}. We neglect fragmentation and energy loss on this path. For example, the Te abundance at the heliopause includes $^{126}$Te from the decay of $^{126}$Sn at the same energy per nucleon.

We assume that nuclei of all energies from this source spread through the same effective volume, so their local density per unit energy before decay is proportional to $Q_T$. For isotropic arrivals the intensity is $J(T)=\beta c\,n(T)/(4\pi)$, so the two local intensity shapes before decay are $\beta T^{-2.4}$ and $p_n^{-2.3}$.

In a single-element scan we scale the surviving fresh nuclei of element $Z$ to the chosen fraction $\eta_Z$ of its interstellar integral $F_Z$, and refit the Galactic injections to the remaining intensity as in Eq.~(\ref{eq:isotope_lis}). Secondary production from heavier nuclei sets a floor to the Galactic contribution and hence an upper limit to the fresh fraction. We report scans for selected elements from Sn to Sm. For the massive-star comparison we vary the composition of the Galactic source alone. When testing neutrino-driven winds at injection, we include one \citet{Farouqi2009} outflow per core collapse and divide its isotope yields by the mean mass returned per event ($24.75\,M_\odot$) before forming the source mixture.

\subsubsection*{Joint fit to the SuperTIGER abundances}
For In through Cs we fix the ordinary source by extending the lighter-volatile trend of \citet[Fig.~10]{Osborn2026}. Their trend gives the injection enhancement relative to the source material on a scale where Fe is 50. Applied to the abundances by number in our 80:20 mixture, it gives
\begin{equation}
 \frac{Q_Z^{\rm ord}}{Q_{\rm Fe}}
 =\left(\frac{N_Z}{N_{\rm Fe}}\right)_{\!80:20}
   \frac{1.3 Z^{2/3}}{50},\qquad 49\leq Z\leq55 .
\end{equation}
The same mixture sets the isotope fractions within each ordinary element.

The nearby source supplies these seven elements with amplitudes $C_Y$ at acceleration. If $D_{Z,A;Y}(T)$ nuclei of isotope $(Z,A)$ reach the heliopause per nucleus accelerated as element $Y$, the total interstellar intensity is
\begin{equation}
 J_{Z,A}(T)=J^{\rm ord}_{Z,A}(T)
            +w(T)\sum_{Y=49}^{55}C_Y D_{Z,A;Y}(T),
 \qquad
 w(T)=\frac{\beta(T)Q_T(T)}{\int_B\beta Q_T\,\mathrm{d}T}.
\end{equation}
The decay calculation for $D_{Z,A;Y}$ starts with the isotope fractions of $Y$ at the chosen acceleration age. In this way nuclei accelerated as Sn or Sb can supply Te, and Cs can supply Ba. We fit the seven fresh amplitudes and the free Galactic injections together, requiring nonnegative source strengths and comparing the summed isotope intensities integrated over $B$ with the elemental targets $F_Z$ in Eq.~(\ref{eq:lis}).

\newpage
\section{From interstellar spectra to fluences at the telescope}
\label{app:modulation}

For each $A/Z$ and arrival energy per nucleon $T_i$, we use COSMICA to trace ion trajectories backwards from 1~au to the heliopause. Trajectories starting at the same $T_i$ reach the heliopause at different energies. We use this distribution to construct row $i$ of the transfer matrix $K^{A/Z}$, whose columns correspond to the interstellar energies $T_j$. Applying this matrix gives the spectrum at the telescope,
\begin{equation}
 J_{\rm L1}(T_i)=\sum_j K^{A/Z}_{ij}\,J_{\rm LIS}(T_j).
\end{equation}
Each trajectory contributes a weight $(R_{\rm L1}/R_{\rm HP})^2$, where the rigidities refer to the telescope and the heliopause, respectively. We distribute this weight between the two grid points bracketing the energy at the heliopause by linear interpolation in $\log T$.

We average over trajectories for each solar rotation, weighting the rotations by their duration within the three ten-year intervals starting on 1~September 1986, 1~August 1996 and 1~December 2008. We reuse the resulting matrix for all source compositions. Multiplying the mean intensity by the live time of one mission gives the fluence at the entrance window. For Zn we distribute the modulated elemental fluence in the measured CRIS proportions (Sect.~\ref{sec:source_to_instrument}). Table~\ref{tab:modulation_check} illustrates the effects of solar modulation and source composition.

\begin{table}[!htbp]
\centering
\caption{Isotope ratios at 750~MeV per nucleon for the propagated spectra normalized with Eq.~(\ref{eq:lis}). The reference mixture (80:20) is shown before and after solar modulation. The 70:30 column gives the telescope ratios for a source containing 30\% massive-star ejecta by mass. For Xe we also give the ratio for a 10\% fresh r-process contribution to the elemental integral in $B$ at the two acceleration ages. Zn at the telescope is fixed to CRIS.}
\label{tab:modulation_check}
\newcommand{\modulationRows}{%
\isotope{68}{Zn}/\isotope{64}{Zn} & 1.012 & 0.337 & 0.337 & \multicolumn{2}{c}{---} \\
\isotope{76}{Ge}/\isotope{74}{Ge} & 0.114 & 0.117 & 0.107 & \multicolumn{2}{c}{---} \\
\isotope{86}{Kr}/\isotope{84}{Kr} & 0.418 & 0.423 & 0.455 & \multicolumn{2}{c}{---} \\
\isotope{100}{Mo}/\isotope{98}{Mo} & 0.365 & 0.371 & 0.359 & \multicolumn{2}{c}{---} \\
\isotope{136}{Xe}/\isotope{130}{Xe} & 0.809 & 0.814 & 0.795 & 1.069 & 1.063 \\
}

\begin{tabular}{@{}lrrrrr@{}}
\toprule
 & LIS & \multicolumn{4}{c}{At the telescope} \\
\cmidrule(lr){3-6}
Isotope ratio & 80:20 & 80:20 & 70:30 & Fresh, 10 yr & Fresh, 1 Myr \\
\midrule
\modulationRows
\bottomrule
\end{tabular}
\end{table}
\newpage

\section{Reconstruction and detection thresholds}
\label{app:reconstruction}

\subsubsection*{From incident nuclei to mass peaks}
As the angle $\theta$ to the normal increases, the projected area of the telescope decreases while the ion traverses more material before reaching the tower. For an isotropic flux we integrate the fluence over both faces of all eight modules with the angular weight $\cos\theta\,\mathrm d\Omega$, accounting for $69/\cos\theta$~mg\,cm$^{-2}$ of aluminium and $1.2/\cos\theta$~mm of tracker silicon along the track. If it reacts in the window, we follow the heaviest fragment, assuming that it retains the incident direction and energy per nucleon.

For a track that would stop in the tower, the probability of reaching the stopping point without a nuclear reaction is $\exp(-\tau)$, where $\tau$ is the inelastic optical depth along the track. We draw independent Poisson counts for intact stops and for each accepted reaction channel. An ion that loses neutrons in silicon can still contribute to a lighter isotope peak of the same element.

\subsubsection*{Separating overlapping peaks}
For a measured mass $m_i$ with uncertainty $\sigma_i$, let $d_i$ be its distance to the nearest allowed isotope mass number. The individual-track fit uses all tracks with $d_i\leq3\sigma_i$. We estimate their isotope fractions $q_A$ by maximizing the log likelihood
\begin{equation}
 \ell(\boldsymbol q)=\sum_{i:\,d_i\leq3\sigma_i}
 \log\!\left[\sum_A q_A\exp\!\left(-\frac{(m_i-A)^2}{2\sigma_i^2}\right)\right],
 \qquad q_A\geq0,\qquad \sum_A q_A=1 .
 \label{eq:mixture}
\end{equation}

For the mass-only fit we first histogram all measured masses, including the tracks outside the individual selection. If bin $j$ contains $n_j$ tracks and $P_{Aj}(\sigma)$ is the integral over this bin of a unit-area Gaussian centred on $A$, we minimize
\begin{equation}
 S=\sum_j\left[n_j-\sum_A N_A P_{Aj}(\sigma)\right]^2,\qquad N_A\geq0 .
\end{equation}
The peak areas $N_A$ and the common width $\sigma$ are fitted for each element in each mission. After each fit we discard any remaining track with $d_i>3\sigma$ at the fitted width. We then refit the retained counts, integrating each Gaussian over the retained part of each bin, and stop when the selection stabilizes.

\subsubsection*{Correcting for differences in stopping range}
In the individual-track fit, the isotope count $\hat N_A$ is the fitted fraction multiplied by the total number of selected tracks. In the mass-only fit, $\hat N_A$ is the area of the fitted peak inside the final selection. Even at the same energy per nucleon, two isotopes can have different ranges in silicon and hence different probabilities of stopping in the tower. To isolate this effect, we average the geometric acceptance for stops, $G_A(T)$, over the same iron fluence at the entrance window, $\Phi_{\rm Fe}^{\rm L1}(T)$, for every isotope. The corrected ratio of isotopes $a$ and $b$ is then
\begin{equation}
 \bar G_A=\frac{\int \Phi_{\rm Fe}^{\rm L1}(T)\,G_A(T)\,\mathrm dT}
                 {\int \Phi_{\rm Fe}^{\rm L1}(T)\,\mathrm dT},
 \qquad
 \hat R_{a/b}=\frac{\hat N_a}{\hat N_b}\,\frac{\bar G_b}{\bar G_a}.
\end{equation}
We obtain the isotope fractions $\hat f_A$ by normalizing $\hat N_A/\bar G_A$ to unit sum within the element.

\subsubsection*{Detecting enrichment}
We report the median ratio $R_{50}$ and the central 68\% interval $[R_{16},R_{84}]$ across missions. Its half-width divided by the median gives the relative uncertainty $(R_{84}-R_{16})/(2R_{50})$.

We use the distribution of the corrected ratio $\hat R_{a/b}$ in 10\,000 missions with the reference composition to set a one-sided $3\sigma$ threshold. If enrichment raises the ratio, we take the thirteenth largest defined reference value and count a detection when the measured ratio exceeds it. If enrichment lowers the ratio, we use the thirteenth smallest value and count measurements below it. For the Xe ratio with two isotopes in the numerator we add the fractions of $^{134}$Xe and $^{136}$Xe.

A positive numerator with a vanishing denominator gives an infinite ratio. A mission with an undefined ratio or an unsuccessful fit contributes no detection. The detection probability is the fraction of all 10\,000 missions that pass the threshold. We interpolate between the simulated compositions to find the fresh fraction at which the detection probability reaches 50\%.

To estimate how precisely the massive-star ejecta fraction could be measured, we take the median isotope ratio for the 80:20 mixture as the measured value. Table~\ref{tab:light_ratios} gives the range of ejecta fractions for which this value lies within the central 68\% interval of the simulated measurements.

\section{Varying the Galactic transport model}
\label{app:propagation_sensitivity}

For each of the 10\,000 transport calculations in Sect.~\ref{sec:transport_sensitivity}, we multiply the escape grammage, gas density and GLOBAL cross sections for electron attachment and stripping by four independent factors. Each factor is constant in energy and has the form $2^u$, with $u$ uniform on $[-1,1]$. We keep the rigidity dependence of the escape grammage, the He/H ratio and the ionized fraction of hydrogen fixed. If the grammage and density factors are $g$ and $d$, the mean escape time at a given rigidity changes by $g/d$. Varying the density at fixed grammage thus changes the time available for radioactive decay at the same column of traversed gas.

In each calculation we also vary the HEIR fragment yields before following the decays of the products. For every projectile and fragment we draw two further factors from the same distribution, one for H and one for He, and apply each across the energy grid. For each projectile and target we balance the increases and decreases at each energy by scaling down whichever sum is larger, thereby redistributing the original summed yield among the populated fragment channels. The total Glauber--Gribov inelastic cross section stays fixed.

We refit the Galactic source amplitudes to the same elemental integrals over 1--100~GeV per nucleon in each calculation and propagate the isotope spectra to the telescope. For each isotope pair we select the transport models giving the lowest and highest expected ratio of intact stops after the mass selection and stopping-range correction (\ref{app:reconstruction}). The two models can differ from pair to pair. At each endpoint we simulate 10\,000 ten-year missions, including reactions in aluminium and silicon, and fit the mass spectra using individual track widths. The 16th and 84th percentiles of these fits give the statistical interval for that particular transport model.

We repeat the procedure for the two injection spectra using the same random transport factors. For each law the missions at each endpoint of its 80:20 background set a one-sided $3\sigma$ cut. We apply that cut to the enriched SuperTIGER missions calculated with the same spectrum and nominal transport at each acceleration age.

For the lighter elements, we propagate the purely protosolar and 80:20 compositions through the same 10\,000 transport models, refitting the elemental amplitudes for each composition. We first compare the two compositions at the nominal transport parameters. We then allow the parameters to differ between the two compositions. If adding massive-star ejecta lowers the ratio, we compare the lowest protosolar prediction with the highest prediction for the 80:20 mixture. If it raises the ratio, we reverse the choice of endpoints. In each comparison the protosolar missions set the cut, and the fraction of 80:20 missions passing it gives the detection probability for the specified models.

\section*{Acknowledgements}
The study was conducted under the state assignment of Lomonosov Moscow State University.

\begingroup
\raggedright
\interlinepenalty=10000
\bibliographystyle{asr-harv-dataset}
\bibliography{references}
\endgroup
\end{document}